\documentclass[11pt,a4paper]{article}

\usepackage{cmap}
\usepackage[T1]{fontenc}
\usepackage{lmodern}
\usepackage[utf8]{inputenc}
\usepackage[a4paper,margin=2.4cm]{geometry}
\usepackage{amsmath,amssymb}
\usepackage{graphicx}
\usepackage{float}
\usepackage{array}
\usepackage{tabularx}
\usepackage{booktabs}
\usepackage[font=small,labelfont=bf]{caption}
\usepackage[hidelinks]{hyperref}

\newcolumntype{L}{>{\raggedright\arraybackslash}X}
\newcolumntype{C}{>{\centering\arraybackslash}X}
\newcolumntype{R}{>{\raggedleft\arraybackslash}X}

\title{\textbf{Decoupling learning and behavioral updating promotes cooperation in spatial public goods games}}
\author{ Paulina Thomas\thanks{Facultad de Ingeniería, Universidad San Sebastián, Chile. \texttt{pthomass@correo.uss.cl}}
  \and
  Carlos Cartes\thanks{Corresponding author. Facultad de Ingeniería, Universidad San Sebastián, Chile. \texttt{carlos.cartes@uss.cl}}}
\date{\today}

\begin{document}
\maketitle

\begin{abstract}
\noindent We study the evolution of cooperation in spatial public goods games where agents learn by Q-learning rather than by imitation. Standard implementations conflate two timescales: the round-by-round update of the value memory and the re-evaluation of the behavioral policy. We decouple them by introducing the behavioral update interval ($\rho$) as an independent control parameter, while the Q-table continues to update every round. Using a controlled protocol on three topologies (regular lattice, small-world, scale-free) with fixed simulation time ($T=10^5$ for all $\rho$), vanishing residual exploration ($\varepsilon_{\min}=0$) and paired network realizations, we characterize the (quasi-)stationary cooperation level $C(r,\rho)$. Under high synergy ($r=6>G$, coordination regime on the regular lattice), $C(\rho)$ is non-monotonic with an interior optimum in the window $\rho\in[10,30]$ (grid argmax $\rho=16$; quadratic vertex $\rho\approx11$--13; $\Delta C<0.012$ across the window) in all three topologies. We separate two effects that the literature conflates: the Q-learning vs Fermi gap ($-0.14$ to $-0.17$ at $r=6$; standard Fermi imitation outperforms Q-learning when the neighbor is resampled each round as prescribed by the rule), and the inertia effect proper, i.e.\ the paired $\Delta C$ between $\rho=16$ and $\rho=4/50$ within Q-learning ($+0.010$ to $+0.041$; $p_{\mathrm{holm}}\le1.6\times10^{-10}$, $d_z\in[1.75,10.41]$). A Fermi$_{\rho}$ control with the same dwell time and staggered phases stays at near-full cooperation ($C\approx0.91$--$1.00$) for all $\rho$ and shows no interior optimum in the lattice and small-world networks, indicating that the U-shaped response at intermediate cooperation levels is tied to value learning. The optimum coincides with the maximum spatial coherence of cooperative clusters, while the gap of individual Q-values does not reproduce it. A frozen-initial control shows that the apparent monotonic growth under low synergy ($r=3$) is retention of the initial condition under ultra-slow drift, not a sustained cooperative regime. A pairwise invasion analysis shows that fast decision regimes are invaded by higher-inertia mutants, whereas no resident in the window $\rho\in[10,50]$ is invaded by any mutant: the optimal window is weakly evolutionarily stable against rare mutants with alternative decision frequencies. Results are conditional on $\gamma=0.9$, accumulated (non-normalized) payoffs and $\varepsilon_{\min}=0$: with residual exploration $\varepsilon_{\min}=0.01$ the interior optimum disappears, whereas fixing the behavioral-update budget instead of $T$ leaves it unchanged.
\end{abstract}


\vspace{1em}
\section{Introduction}

Cooperation among self-interested individuals is one of the most enduring puzzles in evolutionary biology, economics and the social sciences. From microbes sharing diffusible public goods to human communities sustaining common resources, the persistence of cooperative behavior often contradicts the narrow prediction of individual rationality. To explain this phenomenon, a rich family of theoretical models has been developed over the past decades. Classic frameworks include kin selection, direct and indirect reciprocity, group selection, and network reciprocity, each identifying conditions under which cooperators can survive or even dominate. Within evolutionary game theory, these ideas have been formalized through canonical models such as the Prisoner's Dilemma, the Snowdrift game and the Public Goods Game (PGG), implemented both in well-mixed populations via replicator dynamics and in structured populations where interactions are constrained by space or by a network. These structured models have shown that population structure itself --- clustering, degree heterogeneity, and temporal dynamics --- can fundamentally alter the fate of cooperation, and a large literature has been devoted to characterizing how different update rules and interaction topologies shift the balance between cooperation and defection.

One of the central problems of evolutionary game theory is understanding why cooperation manages to persist in a population of selfish individuals. In a well-mixed public goods game ---where anyone can interact with anyone--- contributing to a common pool is costly for the contributor but benefits the whole group, so the individually rational strategy is not to cooperate and to free-ride on others' contributions; if everyone reasons the same way, the pool disappears and the entire group loses. The \textbf{spatial cooperation} refers to the version of the problem in which these interactions do not occur against the whole population but within a neighborhood fixed by a network: each individual interacts only with their immediate neighbors, and the structure of that network ---who is whose neighbor--- determines whom each action can benefit or exploit. Nowak and May [1] showed that simply introducing this spatial structure ---restricting interactions to a neighborhood, instead of the whole population--- is enough for the conclusion of the well-mixed case to change drastically: cooperators can cluster into groups that mutually protect each other from exploitation by non-cooperators, even when cooperation would be unviable in the well-mixed version of the same game. This mechanism, spatial reciprocity, is one of the five general mechanisms identified for the evolution of cooperation [2], and its systematic study on networks is today a consolidated branch of the literature [3--5]. Network structure is not a mere backdrop: in scale-free networks, where a few nodes concentrate most connections, cooperation can emerge robustly even without other mechanisms [6]. The canonical update rule in this literature is imitative ---the Fermi rule---, in which a player adopts a neighbor's strategy with a probability that depends on the payoff difference between them: there is no proper individual learning, only success-conditioned copying.

The idea that agents in social dilemmas learn from their own experience rather than copying others goes back to the reinforcement-learning tradition in social psychology and sociology [34]. A more recent line formalizes it with reinforcement-learning agents, typically Q-learning [7], which instead of copying a neighbor learn a value table conditioned on the local state ---for example, the fraction of neighbors who cooperated--- and decide their action based on that table. Zheng et al. [8] show that Q-learning agents incorporating environmental information double or triple cooperation compared to Fermi imitation in the public goods game, although in their model the policy is re-evaluated every round ($\rho=1$ implicit). Shen et al. [9] directly compare Q-learning and Fermi in the spatial game and document qualitative differences in cluster formation and the role of spatial reciprocity between both paradigms. From there the line has rapidly diversified: Shen et al. [10] propose an adaptive exploration scheme to accelerate learning convergence; Kang et al. [11] explicitly condition learning on neighbor state; and, already in 2025, Xie and Szolnoki [12] incorporate reputation into a double Q-learning protocol, while Lv, Li, and Zhao [13] and Yang, Zhang, and Perc [35] study reinforcement learning with explicit environmental feedback, and Zhang, Liu, and Perc [36] combine imitation and value learning in a layered protocol --- evidence that the replacement of imitation by reinforcement learning in spatial public goods games is today an active and expanding line.

Within this line, two antecedents are especially relevant for the question posed here. Song et al. [14] show, in a related context, that there exists an optimal interaction intensity for cooperation via reinforcement learning, qualitatively anticipating the idea that an intermediate temporal or selection scale can be better than the extremes ---although their control parameter is interaction/selection intensity, not an explicit separation between learning and deciding. Even closer in spirit is Yan et al. [15], who introduce a periodic update rule (with interval $\tau$) in the prisoner's dilemma with punishment, periodically alternating between the Fermi rule and an aspiration rule. The difference with the present work is subtle but important: in Yan et al. the periodicity $\tau$ changes the update rule itself ---which mechanism decides, Fermi or aspiration---, while in Zheng et al. [8], Shen et al. [9,10], and Kang et al. [11] ---the works applying Q-learning to SPGG--- value learning and the decision of which action to play occur in the same round, without an intermediate timescale between the two processes.

That is, the literature has already incorporated Q-learning into spatial public goods games, and separately has explored periodicity as a mechanism (alternating decision rules) and optimal interaction intensity as a control parameter; but the temporal coupling between value learning (updating the Q-table) and behavioral policy update (which action is actually played) remains, as far as we know, uncharacterized systematically within Q-learning itself: the Q-table update frequency has not been fixed while the policy re-evaluation interval $\rho$ is varied in isolation. To this conceptual gap adds a methodological gap: much of the SPGG work with Q-learning maintains residual exploration ($\varepsilon_{\min}>0$) and an integration time $T$ that scales with the timescale of interest, which confounds the stationary state with a snapshot of a slow drift and couples the measurement window to the absolute time of each condition ---if $\rho_1 \neq \rho_2$ and at the same time $T_1 \neq T_2$, one cannot tell whether the measured effect corresponds to $\rho$ or simply to one simulation having more time to learn. This work addresses both gaps at once: it explicitly decouples value learning (every round) from behavioral updating (every $\rho$ rounds) in the spatial public goods game with Q-learning, and uses a protocol that fixes $T$ for all $\rho$, eliminates residual exploration, pairs network realizations across $\rho$ conditions, and adds a paired Fermi imitation control ---not to repeat the already-explored ``Q-learning vs. Fermi'' comparison, but to isolate the effect of behavioral inertia against a baseline that lacks an independently adjustable update interval.

The present $\rho$-decoupling differs explicitly from the closest inertia antecedents. Wang \& Szolnoki [23] show for Fermi imitation under weak selection that inertia $\tau$ (probability to keep own strategy) \emph{monotonically} increases the critical $r^\star$ (hinders cooperation) via slowed coarsening; the mechanism is payoff-biased strategy retention, not dwell time per se. Du et al. [24], Liu et al. [25] and related PD inertia studies [26--28] find a \emph{non-monotonic} optimum for intermediate inertia in strong-selection Fermi dynamics, and the temporal-interaction Goldilocks [29] finds an interior $p_{\text{opt}}$ for stochastic interaction. Our novelty is not the generic Goldilocks shape, but its isolation \emph{within} vanilla Q-learning as a value- vs policy-timescale separation: $\rho$ is a strategy-neutral dwell time (random phase $\phi_i$, no payoff bias) while Q-learning continues every round, i.e., an off-policy TD update on a frozen-behavior environment. This is distinct from rule-switching $\tau$ [15], interaction intensity [14], or Fermi inertia $\tau$ [23,24].

\section{Model and Methods}

\subsection{Model Overview}

Before entering the equations, it is worth fixing the intuition. The system has a population of $N$ agents located at the nodes of a fixed network. In each round, each agent plays a binary role ---cooperate or not cooperate--- within local public goods games defined by their neighborhood, receives a payoff, and uses that payoff to update an internal estimate (a value table) of how good each action is in their current situation. What is distinctive about this work is that we introduce \textbf{two distinct clocks} for that agent: a fast clock, which ticks every round and serves to \emph{learn} (update the value table), and a slow clock, which ticks every $\rho$ rounds and serves to \emph{decide} (redraw the effectively played action). In the standard spatial Q-learning literature these two clocks are fused into one; here we separate them and study what happens when $\rho$ grows.

\subsection{The Network and the Spatial Public Goods Game}

A network of $N=10^4$ nodes with mean degree $\langle k \rangle = 4$ is constructed, under three topologies representing qualitatively distinct social structures. The \textbf{regular network} is homogeneous: all nodes have exactly the same number of neighbors and a node's neighbors are also neighbors of each other, generating high local clustering, typical of a neighborhood with stable and localized interactions [3]. The \textbf{small-world network} [16] (here with rewiring probability $p_{\text{rewire}}=0.1$) starts from that regular base and adds a few long-range links that shorten the mean distance between nodes without destroying local clustering: it is the structural signature of many real social networks, where nearby communities remain dense but almost any pair of nodes is connected through few intermediaries. The \textbf{scale-free network} [17] is, in contrast, markedly heterogeneous: a few highly connected nodes (hubs) concentrate most links while most nodes have few neighbors, a heavy-tailed degree distribution characteristic of systems such as the internet, the web, or citation networks; this heterogeneity ---of degree, in scale-free networks [6], of individual contributions, in public goods games [18], or of the leadership role played by the most connected nodes [33]--- favors cooperation and will be relevant for interpreting level differences between topologies in \S{}4. Each node $i$ has degree $k_i$ and belongs to $k_i+1$ groups: the group ``centered on $i$'' (formed by $i$ and its $k_i$ neighbors, of size $G_i=k_i+1$) and a group centered on each of its neighbors. This construction ---standard in the SPGG literature--- is what produces the group overlap that sustains spatial reciprocity.

Let $x_j \in \{0,1\}$ be the strategy of node $j$ in a given round ($x_j=1$ if cooperates, $x_j=0$ if not). For a group $g$ (of size $|g|$), the payoff received by each of its members is

\begin{equation}
\pi_i^{(g)} = \frac{r\,c \sum_{j \in g} x_j}{|g|}, \tag{1}
\end{equation}

that is, each cooperator in the group contributes a cost $c$, the sum of contributions is multiplied by the synergy factor $r$ (the ``public goods multiplier'') and is distributed equally among all group members, whether they cooperate or not. Since each agent participates in $k_i+1$ distinct groups, and also pays the cost $c$ once for each group they belong to if they cooperate, the total payoff of node $i$ in a round is

\begin{equation}
\Pi_i = \sum_{g \ni i} \pi_i^{(g)} \;-\; c\,x_i\,(k_i+1). \tag{2}
\end{equation}

An observation on the parameter regime: in the regular case $G=k+1=5$, and the high-benefit regime uses $r=6>G$. In the well-mixed group game, when $r>G$ cooperating ceases to be strictly dominated and full cooperation is a Nash equilibrium: the strict dilemma relaxes and the game acquires a coordination/free-riding structure, in which the problem is not ``cooperating is strictly dominated'' but coordinating contribution while avoiding exploiting others' effort. The effective dilemma at the individual level is restored here by the spatial structure: each node's payoff still depends on the local composition of its neighborhood and on group overlap, so the local best response can be not to cooperate even when global cooperation is optimal. The evidence is direct: the Fermi imitation control reaches only $C\approx0.25$--$0.51$ even with $r>G$ (\S{}4.7), and spatial public goods games in this range exhibit non-trivial cooperative phases with phase transitions in $r$ [19,3,5]. Note that this condition is topology-dependent: $G=k+1=5$ holds exactly on the regular lattice, but in the scale-free network hub groups have $G_i=k_i+1\gg6$, so $r=6>G_i$ fails for the most connected nodes. The ``coordination regime'' label therefore applies strictly to the lattice, approximately to the small-world case, and only to the low-degree periphery in scale-free networks.

Payoff scheme: we use accumulated payoffs $\Pi_i$ summing $k_i+1$ groups (Eq.~2) without degree normalization; on scale-free networks this couples hub payoff magnitude to degree and explains the inversion $C_{\text{SF}}=0.777<C_{\text{lattice}}$ at $r=6$ vs $C_{\text{SF}}>C_{\text{lattice}}$ at $r=3$ (Results \S{}4.5). Results are conditional on this (standard SPGG) accounting; normalized payoffs would attenuate the scale-free boost [32].

\emph{Implementation details for the vectorized computation of these payoffs and the complete simulation pseudocode are provided in \S{}3 (Model Implementation).}

\subsection{State, Action, and Q-table Update}

Each agent $i$ maintains a value table $Q_i(s,a)$, with $a \in \{D, C\}$ (defect, cooperate) and $s$ a discrete \emph{state} summarizing the relevant local information: the fraction of $i$'s neighbors who cooperated, discretized into 6 bins (e.g., $[0,1/6), [1/6,2/6), \dots$). With $\langle k\rangle=4$, a degree-4 node has only 5 reachable fractions (0, 0.25, 0.5, 0.75, 1), so one of the 6 bins is never visited --- harmless for the dynamics. This design ---low-dimensional state, binary action--- is the simplest that allows conditioning the decision on the immediate social context without exploding the table size.

Every round, and for \emph{every} agent (regardless of $\rho$), the table is updated with the standard Q-learning rule:

\begin{equation}
Q_i(s_t,a_t) \leftarrow (1-\alpha)\,Q_i(s_t,a_t) + \alpha\big[\Pi_i(t) + \gamma \max_{a'} Q_i(s_{t+1},a')\big], \tag{3}
\end{equation}

with learning rate $\alpha=0.1$ and discount factor $\gamma=0.9$. Here $s_t$ is the state observed at the start of the round, $a_t$ the action effectively played in that round (which may come ``inherited'' from a previous round if it is not time to redraw, see \S{}2.4), and $\Pi_i(t)$ the received payoff. It is important to emphasize that this value update \textbf{does not depend on $\rho$}: it occurs always, every round, with the same frequency. What does depend on $\rho$ is whether the action $a_t$ is a newly chosen action or a frozen action from previous rounds.

A consequence of this design deserves explicit statement. The update \emph{frequency} of the Q-table is constant in $\rho$, but its \emph{distribution} over state-action pairs is not: while an action is frozen, Eq.~(3) updates $Q(s_t,a_{\text{frozen}})$ on every one of the $\rho$ rounds, whereas $Q(s_t,a_{\text{alternative}})$ is never touched. The interval $\rho$ therefore controls two things at once, behavioral inertia and the staleness of the counterfactual value, and the dynamics is best described as an off-policy TD update on an environment whose behavior is frozen between re-evaluations. We quantify this staleness in \S{}4.12 and return to its interpretation in the Discussion.

\textbf{Precision on the temporal sequence of $s_{t+1}$.} For the described synchronous dynamics to be reproducible without ambiguity, it is necessary to fix the exact order in which the state $s_t$, the action $a_t$ and the next state $s_{t+1}$ appearing in the bootstrap term of Eq. (3) are determined. The sequence within a round $t$ is as follows, and applies synchronously over the whole network (i.e., each step completes for all agents before moving to the next):

\begin{enumerate}
\item The state $s_t$ of each agent is observed: the discretized fraction of its neighbors who cooperated in the previous round, i.e., under the actions $a(t-1)$ (for $t=1$, under the random initial actions).
\item The \textbf{behavioral} update is executed: each agent $i$ such that $(t+\phi_i)\bmod\rho=0$ redraws its action via the $\varepsilon$-greedy policy over $Q_i(s_t,\cdot)$, obtaining $a_i(t)$; the rest of the agents keep $a_i(t)=a_i(t-1)$ (frozen action).
\item The payoffs $\Pi_i(t)$ of the whole network are computed on the actions $a(t)$ fixed in step 2.
\item The next state $s_{t+1}$ ---the discretized fraction of cooperating neighbors of each agent--- is evaluated on these same actions $a(t)$, i.e., on the neighborhood the agent actually faced while earning $\Pi_i(t)$.
\item The Q-table update is applied, $Q_i(s_t,a_t)\leftarrow\dots+\gamma\max_{a'}Q_i(s_{t+1},a')$, and $s_{t+1}$ becomes the state observed at the start of round $t+1$.
\end{enumerate}

In other words, each round follows the standard observe--act--reward--observe cycle of reinforcement learning: the agent acts on the state it observed before acting, receives the payoff generated by the actions played in the round, and bootstraps on the state produced by those same actions, which is also the state on which its next decision will be based. Because every step is completed for the whole network before the next one starts, no agent's update depends on a partially updated neighborhood. The pseudocode in \S{}3.2 follows this order.

\subsection{The Temporal Decoupling: The Behavioral Update Interval $\rho$}

This is the central piece of the model. Each agent is assigned, at the start of the simulation, a random individual phase $\phi_i \sim \mathcal{U}\{0,\dots,\rho-1\}$ (to prevent all agents from redrawing their action in a synchronized way, which would introduce a global periodicity artifact). In each round $t$, agent $i$ only \textbf{redraws} their action ---i.e., applies the $\varepsilon$-greedy policy over their current $Q_i$ table and decides a new action--- if $(t+\phi_i) \bmod \rho = 0$. In any other round, the played action is identical to that of the previous round: it remains \emph{frozen}, even though the underlying $Q_i$ table continues to update with Eq. (3).

Note that $\rho=1$ recovers exactly the standard case in the literature (action and table update in the same round), while $\rho \to \infty$ corresponds to a policy fixed once at the start of the simulation, which never redraws again even though the table keeps learning ``in the void''. The intermediate range of $\rho$ is precisely the one that does not exist in classical imitation literature nor in standard spatial Q-learning implementations, and is the object of study of this work. This decoupling falls within the tradition of \textbf{temporal scale separation} in evolutionary dynamics: Roca et al. [20,21] showed that the ratio between the timescale of selection/reproduction and that of the game determines which strategies dominate, often diverging from the replicator limit. The difference is that there the scale ratio is a fixed environmental parameter, while here the behavioral scale $\rho$ is an attribute of the agent itself: the decoupling not only modulates the dynamics, but one can ask whether that attribute is itself stable against agents deciding at another frequency --- a question we address with an invasion analysis in \S{}2.7.

From the perspective of nonlinear dynamics and complex systems, the model is a slow-fast system: fast Q-learning (every round) drives a slow behavioral variable (frozen action for $\rho-1$ rounds). The staggered phases $\phi_i$ avoid global synchrony, while the emergent coherence length (mean cluster size) and the ultra-slow drift at $r=3$ ($\rho=12000$, $0$--$7\%$ converged) are signatures of critical slowing and pattern formation. The window $\rho\in[10,30]$ can be read as an inertia-induced stabilisation of the cooperative fixed point.

\emph{The full simulation pseudocode for a given $\rho$ is provided in \S{}3.2.}

\subsection{$\varepsilon$-greedy Exploration}

The exploration probability $\varepsilon_t$ decays geometrically once per round (not once per $\rho$ cycle, since it depends on absolute simulation time):

\begin{equation}
\varepsilon_{t+1} = \max\big(\varepsilon_{\min},\ \varepsilon_t\,\varepsilon_{\text{decay}}\big), \qquad \varepsilon_0=0.5,\ \ \varepsilon_{\text{decay}}=0.999,\ \ \varepsilon_{\min}=0. \tag{4}
\end{equation}

The characteristic scale of this decay is $\approx 1/(1-\varepsilon_{\text{decay}}) \approx 10^3$ rounds, i.e., much shorter than the total horizon $T=10^5$. By setting $\varepsilon_{\min}=0$ (instead of a positive residual value, as is common in the literature), tail stochastic exploration is eliminated: in the measurement window each agent's action ceases to oscillate due to exploration and becomes entirely determined by the Q-table frozen between re-evaluations. This is what allows distinguishing, with the convergence criterion of \S{}4.1, a truly stationary regime from a trajectory with slow drift.

\subsection{The Imitate Control (Fermi)}

As a reference line, for each (topology, $r$) a single standard imitation model is simulated: same network, same initial conditions (same generator and seed) as the corresponding Q-learning run, with synchronous update via the Fermi rule,

\begin{equation}
P(i \leftarrow j) = \frac{1}{1+\exp\big((\Pi_i-\Pi_j)/K\big)}, \qquad K=0.5, \tag{5}
\end{equation}

i.e., node $i$ adopts the strategy of a randomly chosen neighbor $j$ with a probability that grows with the payoff difference $\Pi_j - \Pi_i$, and $K$ controls the decision ``noise'' (more noise the larger $K$). The same $T$ and $\tau_{\text{tail}}$ as in the Q-learning runs are used. It is important to emphasize the role of this control: Fermi has its own temporal dynamics, but lacks a parameter analogous to $\rho$ that separates ``learning'' from ``deciding'' ---in Fermi both coincide by construction---, so it serves as a baseline without an adjustable timescale against which the effect of Q-learning's behavioral inertia is isolated.

\subsection{Evolutionary Stability of the Decision Interval (Invasion Analysis)}

So far $\rho$ has been treated as a control parameter imposed on the population. To ask whether the optimal inertia could \emph{evolve} ---i.e., whether an agent deciding at another frequency could invade the resident population--- a PIP-style invasion analysis (pairwise invasibility plot; Geritz et al. [22]) is implemented. The design respects the main pipeline (same network, same learning parameters) and only heterogenizes the decision interval between two subpopulations:

\begin{itemize}
\item \textbf{Resident:} homogeneous population with decision interval $\rho_r$, equal for all agents ($\rho_r\in\{1,4,10,16,30,50\}$).
\item \textbf{Mutant:} a fixed fraction $\varepsilon=1\%$ of nodes (chosen randomly per replicate, $rng(9000+\mathrm{rep})$) with decision interval $\rho_m\neq\rho_r$ ($\rho_m\in\{1,2,4,6,10,16,30,50,100,200\}$).
\item \textbf{Learning:} the Q-table and its update are identical for all ($\alpha=0.1$, $\gamma=0.9$, $\varepsilon_{\min}=0$, $r=6$, $c=1$); the \emph{only} trait differing between mutant and resident is the policy re-evaluation interval ($\rho_i$ per agent). The individual phase $\phi_i$ and initial policy are drawn as in the base model.
\item \textbf{Fitness:} for each agent, mean payoff per round over the stationary window $[T-\tau_{\mathrm{tail}},T)$; invasion fitness $s(\rho_m,\rho_r)=\overline{\pi}_{\mathrm{mutant}}-\overline{\pi}_{\mathrm{resident}}$.
\item \textbf{Paired design:} for (topology, replicate, $\rho_r$), the agent seed is $1000\cdot\mathrm{rep}+\rho_r$ and \textbf{independent of $\rho_m$}, so that all $\rho_m$ cells share the same environment realization for a given $\rho_r$. To eliminate sampling bias from the fixed mutant node subset, the diagonal cell ($\rho_m=\rho_r$) is subtracted from each cell, which measures exactly that subset when behaviorally identical to the resident: $s_{\mathrm{adj}}(\rho_m,\rho_r)=s(\rho_m,\rho_r)-s(\rho_r,\rho_r)$, on the same network and replicate. $N=10^4$, $T=10^5$, $\tau_{\mathrm{tail}}=2\times10^4$ and 30 paired replicates are reported (Fig.~\ref{fig6}). A resident $\rho_r$ is declared \textbf{non-invadable} if no mutant $\rho_m\neq\rho_r$ shows significant $s_{\mathrm{adj}}>0$ (paired t-test, df=29, Holm-Bonferroni at $\alpha$=0.05, one family of 54 tests per topology), and a mutant is \textbf{rejected} if $s_{\mathrm{adj}}<0$ significant.
\end{itemize}

\section{Model Implementation}

\subsection{Vectorized Payoff Computation}

In practice, the SPGG payoff structure of Eqs. (1)--(2) is implemented in vectorized form with a sparse incidence matrix $B \in \{0,1\}^{N \times M}$, where $M$ is the number of groups and $B_{jg}=1$ if node $j$ belongs to group $g$. The contribution vector per group is $B^{\top} x$ (with $x$ the strategy vector), the distributed payoff per group is $r\, c\, (B^{\top}x) \oslash s$ (where $s$ is the group size vector and $\oslash$ denotes element-wise division), and the total payoff vector is obtained by distributing that result back to the nodes via $B$ and subtracting the paid cost. This operation, performed with sparse algebra, allows simulating $N=10^{4}$ nodes and $T=10^{5}$ rounds in reasonable times without looping node by node in pure Python.

\subsection{Simulation Pseudocode}

The following pseudocode summarizes the main simulation loop for a network and a fixed $\rho$ value, following the order specified in \S{}2.3 (state observed before acting, next state evaluated on the actions that generated the payoff):

\begin{verbatim}
Initialize network G (N nodes, fixed topology)
Initialize Q_i(s,a) = 0 for all agents i, state s, action a
Assign individual phase phi_i ~ U{0,...,rho-1} for each agent i
Assign random initial action a_i(0) for each agent i
For each node i: s_i(1) <- bin of fraction of neighbors cooperating
                           under the initial actions a(0)
epsilon <- epsilon_0

For t = 1, ..., T:
    # BEHAVIORAL update: resolved for the ENTIRE network
    For each node i:
        if (t + phi_i) mod rho == 0:
            with probability epsilon: a_i(t) <- random action
            else:                    a_i(t) <- argmax_a Q_i(s_i(t), a)
        else:
            a_i(t) <- a_i(t-1)        # action remains frozen

    Compute payoff vector Pi(t) for entire network
    using sparse incidence matrix B (vectorized),
    on actions a(t)

    For each node i: observe next state s_i(t+1)
                      (fraction of neighbors cooperating under a(t))

    # VALUE update: occurs always, every round
    For each node i:
        update Q_i(s_i(t), a_i(t)) with TD rule (Sec. 2.3),
        using Pi_i(t) and max_a' Q_i(s_i(t+1), a')

    epsilon <- max(epsilon_min, epsilon * epsilon_decay)

Measure C(t) = fraction of cooperators in stationary window [T - tau_tail, T]
\end{verbatim}

\subsection{Experimental Parameters}

All simulations share the parameters summarized in Table 1. This table consolidates the core, robustness and invasion-analysis settings in one place to facilitate reproducibility.

\begin{table}[H]
\caption{Experimental parameters used in all simulations.\label{tab1}}
\begin{tabularx}{\textwidth}{lL}
\toprule
\textbf{Parameter} & \textbf{Value} \\
\midrule
$N$ & $10^3$--$10^4$ (core: $10^4$; robustness: $10^3, 3\cdot10^3, 10^4$) \\
$k$ (degree) & 4 \\
$p_{\mathrm{rewire}}$ & 0.1 \\
$T$, $\tau_{\mathrm{tail}}$ & $10^5$, $2\cdot10^4$ \\
$\alpha, \gamma, \varepsilon_0$ & 0.1, 0.9, 0.5 \\
$\alpha$ (sensitivity sweep) & $0.05, 0.1, 0.2$ (three topologies, $r=6$) \\
$\varepsilon_{\min}$ & 0.0 \\
$c$ & 1.0 \\
$r$ & 3.0 / 6.0 (response surface: 3.0--6.0 in steps of 0.5) \\
$\rho$ & $4$--$50$ ($r=6$), $100$--$12000$ ($r=3$), $2$--$30$ ($\alpha$ sweep), $\infty$ (frozen-initial control) \\
$\mathrm{seed}_{\mathrm{net}}$ & $7000+\mathrm{rep}$ \\
$\mathrm{seed}_{\mathrm{ag}}$ & $1000\cdot\mathrm{rep}+\rho$ \\
Fermi $K$ & 0.5 \\
Paired replicates & 30 \\
Invasion: $\varepsilon$ (mutants) & 0.01 (1\% of nodes) \\
Invasion: $\rho_r$ (resident) & $\{1,4,10,16,30,50\}$ \\
Invasion: $\rho_m$ (mutant) & $\{1,2,4,6,10,16,30,50,100,200\}$ \\
Invasion: mutant node seed & $9000+\mathrm{rep}$ \\
\bottomrule
\end{tabularx}
\end{table}

\textbf{Data and code availability.} All data supporting the figures and tables are archived at Zenodo (DOI: \href{https://doi.org/10.5281/zenodo.22998321}{10.5281/zenodo.22998321}) and in \texttt{results/*.csv} (one row per run, 30 paired replicates per cell, e.g., \texttt{E1\_r6\_rho\_grid.csv} for the core $r=6$ grid, \texttt{EF\_fermi\_controls.csv} for the Fermi and Fermi$_{\rho}$ controls; SHA-256 checksums in \texttt{hashes.txt}), and the simulation and analysis code is in \texttt{sim\_core.py}, \texttt{run\_experiments.py} and \texttt{make\_figures.py} in the same archive (exact package versions in \texttt{requirements.txt}: \texttt{numpy}, \texttt{scipy}, \texttt{networkx}, \texttt{matplotlib}, \texttt{pandas}). Network and agent seeds per replicate are listed above, so every run can be regenerated exactly with \texttt{run\_experiments.py}. Two additional controls (finite exploration $\varepsilon_{\min}=0.01$: $C_{4}=0.869$, $C_{16}=0.907$, $C_{50}=0.920$; fixed budget $T\propto\rho$: $C_{4}=0.837$, $C_{16}=0.865$, $C_{50}=0.825$; $n=30$ per $\rho$, lattice, $r=6$; \texttt{E5\_protocol\_controls.csv}) are reported in Fig.~\ref{fig_chaos_controls_v2_1}: the window $\rho\in[10,30]$ is not an artifact of the fixed-$T$ protocol, but it requires $\varepsilon_{\min}=0$.

\section{Results}

The following sections present the experimental protocol that guarantees attribution of effects to $\rho$, the metrics used, and the empirical findings. Each subsection begins with a brief preview of the result that will be shown; statistical details and the description of each figure are given in the main text, and figure captions are kept short and identifying only.

\subsection{Experimental Protocol: Why the Design Eliminates Confounds}

Three design decisions guarantee that the measured effect is attributable to $\rho$ and not to other factors:

\begin{enumerate}
\item \textbf{Fixed simulation time.} $T=10^5$ rounds are used for \emph{all} $\rho$ conditions, with a stationary measurement window $\tau_{\text{tail}}=2\times10^4$ rounds at the end of the simulation. If instead $T$ scaled with $\rho$ (as in part of the previous literature), a larger $\rho$ would also imply more absolute simulation time, and it would not be possible to separate the effect of the behavioral timescale from the effect of ``more time to learn''.

\item \textbf{Quantitative convergence criterion.} Over the $\tau_{\text{tail}}$ window the $C(t)$ time series is split in two halves and a run is declared converged if $|f_C^{\text{2nd half}} - f_C^{\text{1st half}}| < 5\,\text{SEM}(f_C)$. This criterion, combined with $\varepsilon_{\min}=0$, is what allows asserting that a stationary policy state is being measured and not an instantaneous snapshot of a slow drift. In the low-synergy regime ($r=3$) this strict criterion is demanding precisely at the reported grid edge ($\rho=12000$): there only 0\% to 7\% of runs satisfy it under $T=10^5$. In contrast, at $\rho=1000$ the converged fraction is high (97--100\% depending on topology), indicating that residual drift concentrates in the high-inertia regime. Where enough runs converge, the cooperation averages computed over all runs and over the formally converged subset are practically identical (at $\rho=1000$: $0.3615$ vs $0.3616$), and the median absolute tail slope at $\rho=12000$ is only $\approx1.5\times10^{-8}$ per round, indicating that at $r=3$ the system is not oscillating or diverging, but evolving in an \textbf{ultra-slow quasi-stationary regime}: the tail is not ``unconverged'' in the sense of unstable, but shifts more slowly than the employed $\tau_{\text{tail}}$ window. For transparency, we do not report a $\rho^*$ for $r=3$ in Table~\ref{tab2}: the grid argmax at $\rho=12000$ exists on the $T=10^5$ window only, and we make no claim of asymptotic stationarity. As the frozen-initial control of \S{}4.10 establishes, this branch is retention of the initial condition under ultra-slow drift rather than a cooperative fixed point, so the $r=3$ result is stated as ``quasi-frozen and slowly varying on the accessible $[100,12000]$ window, formally non-converged''.

\item \textbf{Paired networks.} For each (topology, replicate) a single network realization is generated, with seed $\text{seednet}=7000+\text{rep}$, which is reused for \emph{all} $\rho$ values of that replicate; only the agent seed ($\text{seedag}=1000\cdot\text{rep}+\rho$) changes between $\rho$ conditions. This enables paired comparisons: the difference $C(\rho_1)-C(\rho_2)$ is computed on the same structural substrate, drastically reducing comparison variance compared to using independent networks per condition.
\end{enumerate}

\subsection{Metrics}

\emph{This section summarizes the quantities measured in the stationary window; details of statistical testing are given here so that the results sections can focus on the empirical patterns.}

$C$ (fraction of cooperators in the stationary window), standard error, convergence, tail slope, action switching rate, mean/max sizes of connected cooperative clusters, and gap $Q_C - Q_D$.

\textbf{Standard error and statistical comparisons.} All figures report the standard error \textbf{across the 30 replicates} ($\mathrm{SEM}=\sigma_C/\sqrt{30}$), computed on the same network substrate (paired replicates by $\mathrm{seed}_{\mathrm{net}}$; \S{}4.1). The intra-run SEM of the temporal window is not used, as it measures transient fluctuation, not estimation uncertainty. Comparisons are \textbf{paired on the same network realization}: for each replicate the difference $C(\rho_1)-C(\rho_2)$ is formed and tested with a paired t-test; the non-parametric Wilcoxon signed-rank test and Cohen's $d_z$ effect size are also reported. All reported $p$-values survive Holm-Bonferroni multiple comparison correction at $\alpha=0.05$. Non-monotonicity (quadratic component) is tested with a mixed model of $C$ on $\log_{10}\rho$ and $(\log_{10}\rho)^2$ with random intercept per replicate ($n=270$, 30 replicates $\times$ 9 $\rho$; $p$ of quadratic term by Wald and LRT vs linear model), and the peak position is bounded with paired bootstrap (2000 resamples).

\subsection{Cooperation in the High-Benefit Regime}

\begin{figure}[H]
\includegraphics[width=\textwidth]{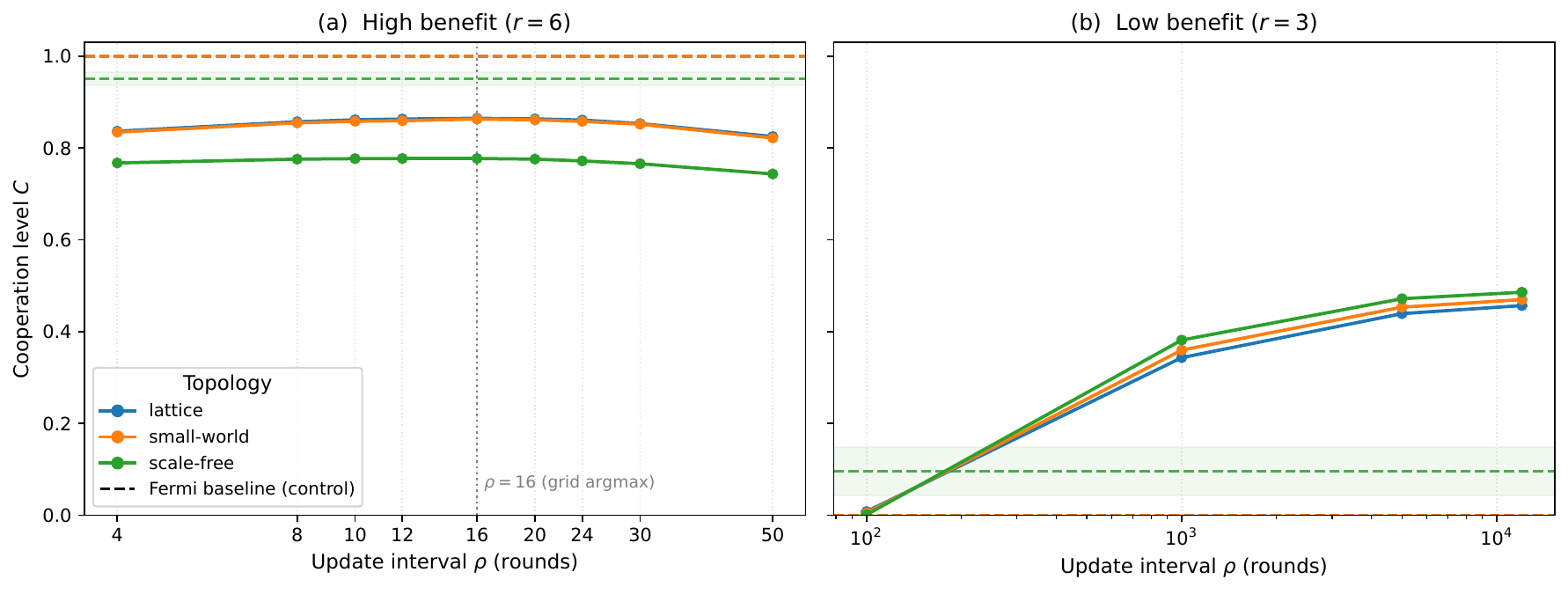}
\caption{Cooperation level $C$ versus update interval $\rho$ in the high- and low-benefit regimes, with the paired Fermi control.\label{fig1}}
\end{figure}

\emph{Preview.} In this section we test whether the behavioral update interval $\rho$ has a systematic effect on cooperation when the public-goods benefit is high ($r=6$). We show that $C(\rho)$ is non-monotonic with a robust internal optimum in the window $\rho\in[10,30]$, and that the effect is consistent across all three topologies (Fig. \ref{fig1}, left panel).

At $r=6$, $C(\rho)$ is \textbf{non-monotonic} with an internal optimum in the window $\rho\in[10,30]$: an intermediate decision inertia outperforms both fast and slow learning. The maximum is \textbf{statistically robust}: paired comparisons on the same network confirm that cooperation at $\rho=16$ significantly exceeds that at $\rho=4$ and $\rho=50$ ($2.5\times10^{-31}\lesssim p \lesssim 1.6\times10^{-10}$ depending on topology and comparison; all six tests survive Holm-Bonferroni correction at $\alpha=0.05$, $p_{\mathrm{holm}}\le 1.6\times10^{-10}$, and non-parametric verification with Wilcoxon signed-rank gives $p<2\times10^{-6}$; large effect sizes, $d_z\in[1.75,10.41]$). Non-monotonicity is further confirmed with a mixed concavity model: the regression of $C$ on $\log\rho$ and its square with random intercept per replicate (replicate as real random effect, $n=270$, 30 replicates $\times$ 9 $\rho$) yields a quadratic coefficient $a<0$ with $z=-58.5$ (lattice), $-54.2$ (small-world), and $-36.7$ (scale-free), $p<10^{-100}$ in all three (LRT of quadratic term vs linear model, $p=1.2\times10^{-155}$, $1.6\times10^{-147}$, and $3.2\times10^{-101}$); the within-estimator with fixed replicates ($df=238$) gives $t=-56.6$, $-52.9$, and $-36.6$ ($p<10^{-98}$), and the fit across cell means is also concave ($R^2\approx0.96$--$0.97$). The concavity sign is confirmed with paired bootstrap of concavity across means ($P(a<0)=1.0$ in all three topologies). The internal maximum is genuine. The precise peak position should be read with caution: $\rho=16$ is the argmax on the grid $\{4,8,10,12,16,20,24,30,50\}$, but the quadratic fit places it at $\sim11$--13 (paired bootstrap: $13.3\,[13.1,13.5]$ in lattice, $13.3\,[13.1,13.4]$ in small-world, and $10.7\,[10.4,10.9]$ in scale-free), and the curve is flat near the maximum (within $[10,30]$, $C$ varies by less than $0.012$ in all three topologies; within $[10,24]$, by less than $0.006$). The robust statement is, therefore, the optimal window $\rho\in[10,30]$ (see \S{}5), not a point value.

For $r=3$, by contrast, the same figure shows a slowly increasing curve with no internal maximum in the accessible range. As the frozen-initial control of \S{}4.10 demonstrates, this increase is \emph{not} a cooperative regime sustained by inertia but the retention of the random initial condition: at $\rho=12000$ each agent re-decides only about 8 times over $T=10^5$, almost none of those draws under exploration, and the measured $C$ tracks $frac_{\text{init}}$. We therefore describe the low-synergy branch as quasi-frozen with ultra-slow drift, and make no claim of a cooperative fixed point there.

Figure \ref{fig1} is organized in two panels that share the vertical axis, labelled ``Cooperation level $C$'' and spanning 0 to 1. The left panel, titled ``High benefit ($r=6$)'', has a logarithmic horizontal axis labelled ``Update interval $\rho$ (rounds)'' covering the grid $\{4,8,10,12,16,20,24,30,50\}$; the right panel, titled ``Low benefit ($r=3$)'', uses the same axis label over the extended grid up to $\rho=12000$. In both panels the internal legend lists the three topologies (``lattice'', ``small-world'', ``scale-free''), each in a distinct colour. Solid lines with circular markers correspond to Q-learning, with SEM error bars across 30 replicates, and horizontal dashed lines of the same colour to the paired Fermi control (which has no $\rho$ parameter). A vertical dotted line in the left panel is annotated ``$\rho=16$ (grid argmax)''.

\unskip

\subsection{Response Surface $C(r,\rho)$: In Which Regime Does the Optimum Appear?}

\begin{figure}[H]
\includegraphics[width=\textwidth]{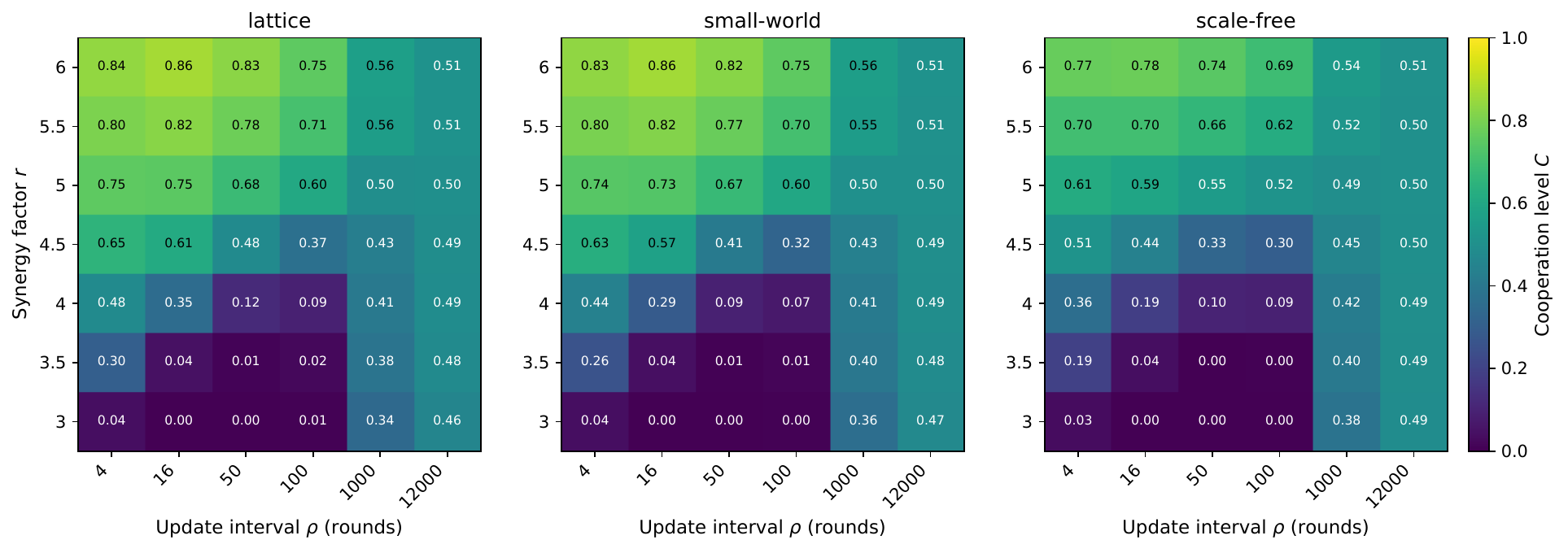}
\caption{Response surface $C(r,\rho)$ by topology.\label{fig2}}
\end{figure}

\emph{Preview.} Here we broaden the view from two $r$ values to the full response surface $C(r,\rho)$. We show that the non-monotonic regime is a feature of the high-benefit regime ($r\gtrsim5.5$), whereas at low benefit no interior optimum exists: $C$ is close to zero for $\rho\le100$ and rises toward $\approx0.5$ only at very high inertia (Fig. \ref{fig2}).

The \textbf{response surface $C(r,\rho)$} maps the domain in which the interior optimum exists. The exploratory sweep $r\in\{3.0,\dots,6.0\}$ indicates that the internal maximum \textbf{does not appear at low benefit}: the non-monotonic regime emerges only for a sufficiently high public goods synergy, around $r\gtrsim5.5$: at $r=5.5$ and $6.0$ the surface maximum over $\rho\le100$ lies at $\rho=16$ in lattice and small-world (in scale-free at $r=6.0$, with a flat top at $r=5.5$: $0.698$ vs $0.697$), whereas for $r\le5.0$ the largest value is at $\rho=4$ and $C$ decreases with $\rho$ up to $\rho=100$. At $r=3$ the measured $C$ increases with $\rho$ above $\rho=100$, but the frozen-initial control (\S{}4.10) shows that this branch reflects retention of the initial condition rather than an inertia-sustained cooperative state, so the low-benefit column of the surface should be read as a quasi-frozen regime and not as a second cooperative phase. The \textbf{non-monotonicity is thus a feature of the high-benefit regime alone}. (Exploratory map whose resolution does not allow asserting a precise critical threshold: we identify no formal phase boundaries, but a response surface; the fine-grid statistics at $r=6$ are in \S{}4.3.)

Figure \ref{fig2} shows three heat maps side by side, titled ``lattice'', ``small-world'' and ``scale-free''. In each map the horizontal axis is labelled ``Update interval $\rho$ (rounds)'' with one column per grid value ($\rho=4,16,50,100,1000,12000$), and the vertical axis is labelled ``Synergy factor $r$'' with ticks from $r=3.0$ to $r=6.0$. Cell colour encodes the stationary cooperation level $C$ averaged over 30 replicates per cell, and the shared colorbar on the right is labelled ``Cooperation level $C$'' and runs from 0 to 1. Numerical annotations inside each cell give the corresponding value of $C$.

\unskip

\subsection{Spatial Coherence as Mechanism}

\begin{figure}[H]
\includegraphics[width=\textwidth]{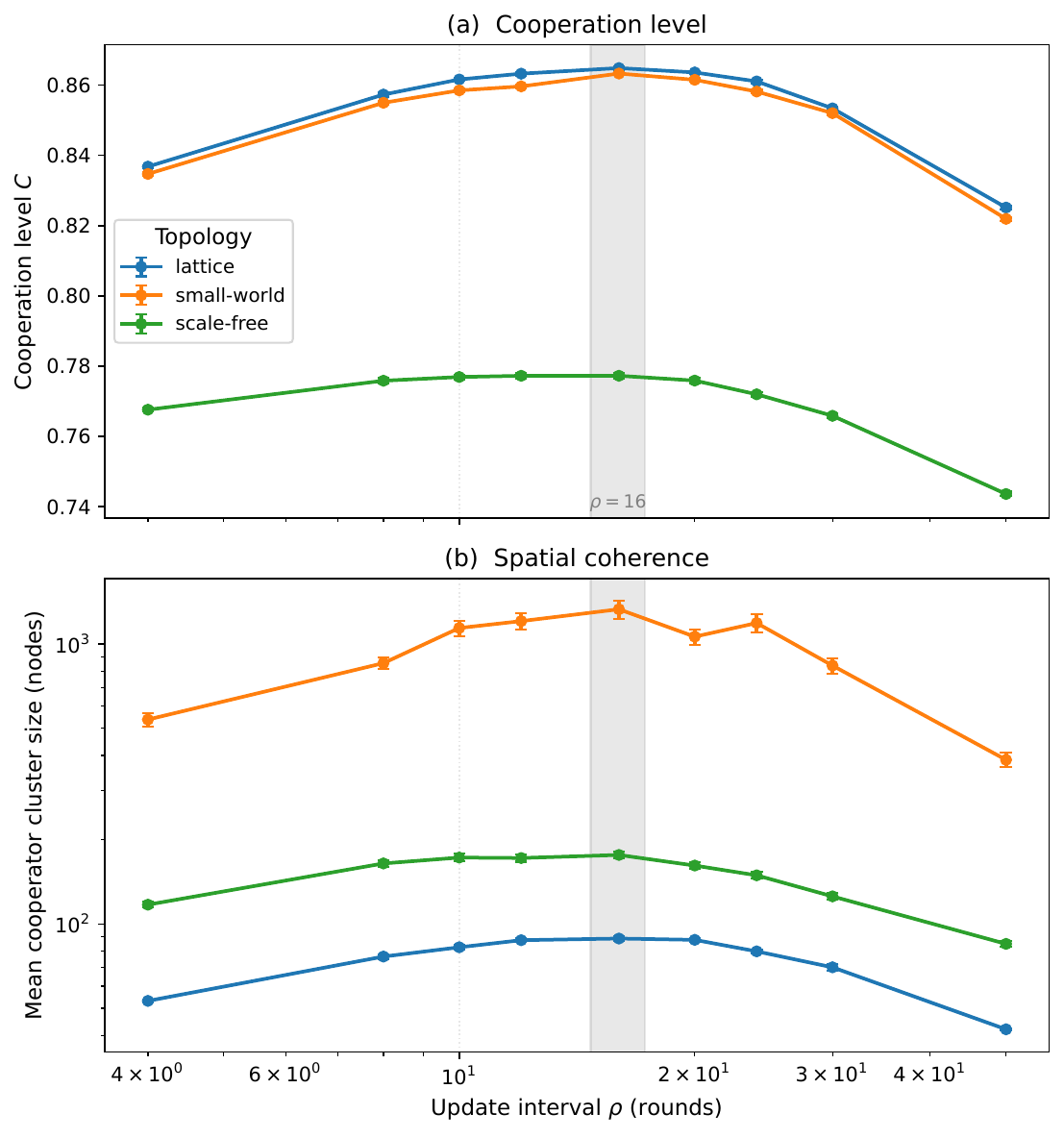}
\caption{Cooperation level and mean cooperator cluster size versus $\rho$ at $r=6$.\label{fig3}}
\end{figure}

\emph{Preview.} This section examines the micro-structural correlate of the cooperation peak. We show that the mean size of connected cooperator clusters traces the same U-shaped curve as $C(\rho)$ and peaks at the same intermediate $\rho$, whereas the individual Q-value gap does not (Fig. \ref{fig3}).

The mean size of connected cooperator clusters follows \textbf{the same U-shaped curve as $C(\rho)$}: at $\rho=16$ clusters are large and coherent, at $\rho=50$ they are fragmented. Spatial coherence peaks in the same intermediate regime as cooperation; this association is consistent with a \textbf{mechanistic interpretation} of an inertia-adaptability balance modulated by spatial reciprocity, although it does not prove it alone. The switching rate vanishes in the stationary window (frozen policies): the policy reaches a \textbf{stationary regime}, not a transient snapshot. The $Q_C-Q_D$ gap \textbf{does not reproduce} the non-monotonic cooperation curve, suggesting the optimum is not simply explained by relative action values.

Figure \ref{fig3} corresponds to $r=6$, $N=10^4$ and 30 replicates, and consists of two stacked panels sharing a logarithmic horizontal axis labelled ``Update interval $\rho$ (rounds)''. Panel (a), titled ``Cooperation level'', has a vertical axis labelled ``Cooperation level $C$''; panel (b), titled ``Spatial coherence'', has a vertical axis labelled ``Mean cooperator cluster size (nodes)''. Both panels plot one line per topology with markers at each grid value of $\rho$, identified in a shared legend as ``lattice'', ``small-world'' and ``scale-free'', with error bars giving the SEM across replicates; panel (b) uses a logarithmic vertical axis. A shaded vertical band annotated ``$\rho=16$'' crosses both panels at the grid argmax.

\unskip

\subsection{Robustness to Network Size}

\begin{figure}[H]
\includegraphics[width=\textwidth]{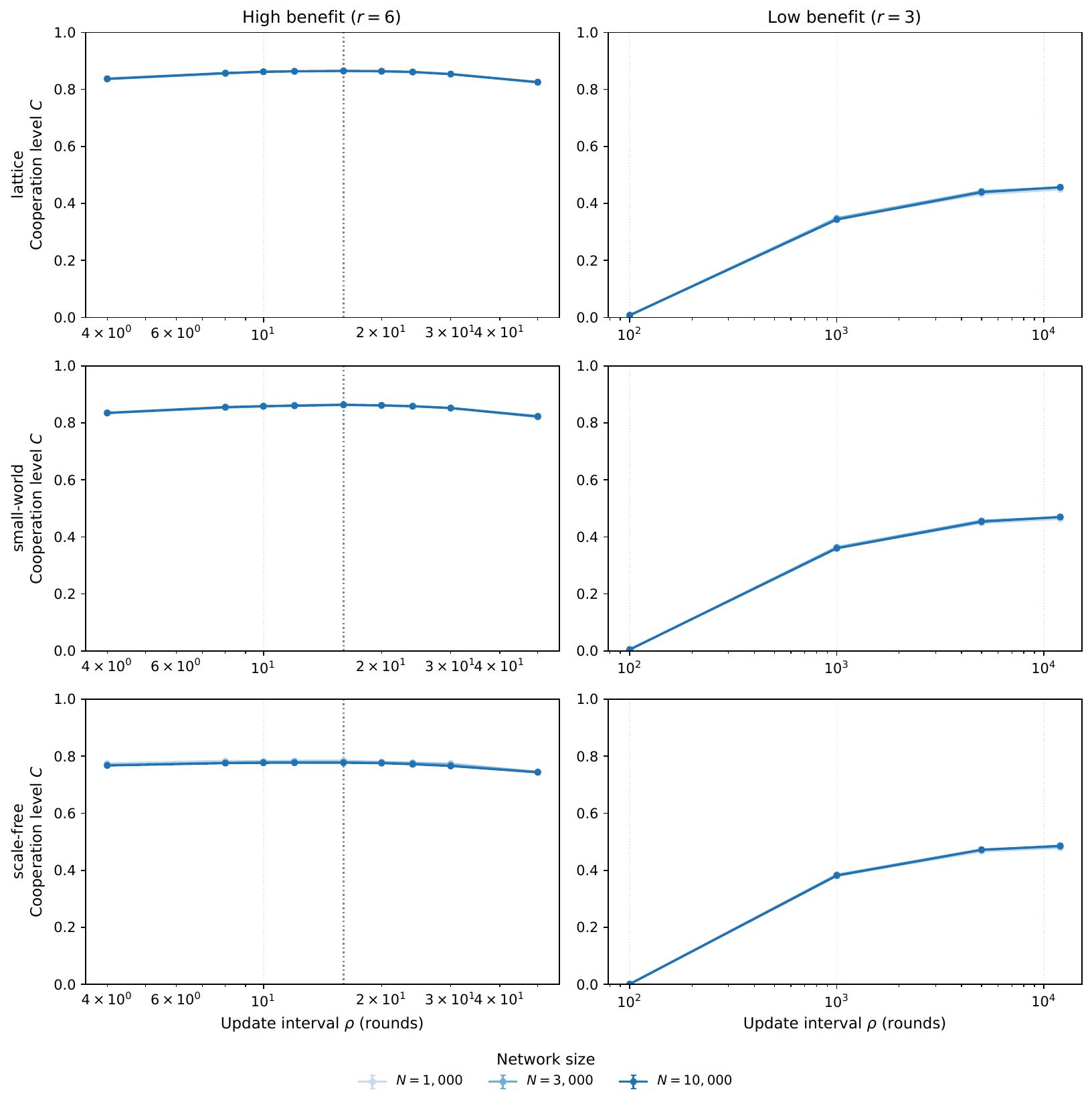}
\caption{$C(\rho)$ for $N\in\{10^3,3\cdot10^3,10^4\}$ in both benefit regimes.\label{fig4}}
\end{figure}

\emph{Preview.} We test whether the interior optimum is a finite-size artifact. By re-sweeping the same $\rho$ grids on networks from $N=10^3$ to $10^4$, we show that both the high-benefit optimum and the low-benefit quasi-frozen branch reproduce across all sizes and topologies (Fig. \ref{fig4}).

The intermediate timescale optimum \textbf{is not a finite-size artifact and reproduces across all three network classes}. Re-sweeping the same $\rho$ grids with networks of $N=10^3$, $3\cdot10^3$ and $10^4$ (same network seeds per replicate and fixed $T$):

\begin{itemize}
\item \textbf{High benefit ($r=6$):} the grid argmax lies in $[10,20]$ for every size and topology ($\rho=16$ in seven of the nine cases; lattice at $N=3\cdot10^3$: $\rho=20$, $C=0.8641$ vs $0.8636$ at $\rho=16$; scale-free at $N=3\cdot10^3$: $\rho=10$, $0.7802$ vs $0.7798$), and within $[10,30]$ $C$ varies by less than $0.012$ at every size. The peak height is stable across $N$ ($C(16)=0.864$--$0.865$ lattice, $0.862$--$0.863$ small-world, $0.777$--$0.785$ scale-free), with the same ordering across topologies ($C_{\mathrm{lattice}}\gtrsim C_{\mathrm{small\_world}}\gg C_{\mathrm{scale\_free}}$).
\item \textbf{Low benefit ($r=3$):} the slow high-inertia increase reproduces for all $N$, with the same ordering across topologies ($C_{\mathrm{scale\_free}}>C_{\mathrm{small\_world}}\gtrsim C_{\mathrm{lattice}}$), and the collapse to defection at $\rho=100$ ($C\le0.008$) is the same across all sizes. Since \S{}4.10 identifies this branch as retention of the initial condition, its size-independence should be read as confirming that the quasi-frozen behavior is a model property, not as evidence of a scale-independent cooperative regime.
\end{itemize}

Both branches are therefore model properties independent of system scale.

Figure \ref{fig4} is arranged as a grid of panels: the left column is titled ``High benefit ($r=6$)'' and the right column ``Low benefit ($r=3$)'', with one row per topology, labelled ``lattice'', ``small-world'' and ``scale-free''. All panels share a logarithmic horizontal axis labelled ``Update interval $\rho$ (rounds)'' and a vertical axis labelled ``Cooperation level $C$''. Within each panel, three curves of increasing colour intensity correspond to the network sizes given in the legend as ``$N=10^3$'', ``$N=3\times10^3$'' and ``$N=10^4$'', with SEM error bars across 30 replicates; the curves for different $N$ overlap almost exactly. In the left column a vertical dotted line marks $\rho=16$.

\unskip

\subsection{Comparison with the Fermi Imitation Baseline}

\emph{Preview.} Here we isolate the role of learning dynamics by comparing Q-learning against the classical Fermi imitation rule on identical networks and initial conditions. We show that standard Fermi imitation reaches higher cooperation than Q-learning at $r=6$, so the Q-vs-Fermi gap must be kept separate from the inertia effect within Q-learning (Table \ref{tab2}).

With identical networks and initial conditions, the imitation baseline is correctly implemented by resampling the imitated neighbor each round, as prescribed by the Fermi rule (\S{}2.6). Under this implementation Fermi reaches \textbf{full or near-full cooperation} at $r=6$: $C_{\mathrm{Fermi}}=1.000$ in lattice and small-world and $C_{\mathrm{Fermi}}=0.951$ in scale-free (converged in 100\% of lattice and small-world runs and in 30\% of scale-free runs). Spatial reciprocity is therefore efficient for Fermi imitation in this regime. Q-learning, by contrast, stabilizes at intermediate levels ($C_{\mathrm{QL}}=0.865$, $0.863$, and $0.777$ at $\rho^*=16$), yielding a \textbf{negative gap}: $\Delta C_{\mathrm{QL}-\mathrm{Fermi}}=-0.135$, $-0.137$, $-0.174$ (Table~\ref{tab2}). This reversal of the previously reported direction reflects the correction of a neighbor-sampling implementation error in earlier versions of the code (see \S{}4.11 for interpretation). \textbf{Two effects remain separable despite this reversal.} The first is the \emph{Q-learning vs Fermi gap} ($-0.14$ to $-0.17$), which reflects the update rule. The second, which is the effect proper to this work, is the \emph{inertia effect within Q-learning}: the paired difference $\Delta C(\rho=16$ vs $4/50)=+0.010$ to $+0.041$ ($p_{\mathrm{holm}}\le1.6\times10^{-10}$, $d_z\in[1.75,10.41]$, \S{}4.3). This inertia effect is present and statistically robust regardless of the Q-vs-Fermi direction. In Table~\ref{tab2}, $\rho^*$ is the grid argmax; at $r=6$ the quadratic vertex of $C$ vs $\log\rho$ lies at $\sim11$--13 and the robust result is the window $\rho\in[10,30]$ (\S{}4.3, \S{}5).

\begin{table}[H]
\caption{Cooperation at the grid argmax and the standard Fermi baseline by (topology, $r$). The last column is the Q-learning vs Fermi gap, which reflects the update rule (negative: standard Fermi outperforms Q-learning when neighbors are correctly resampled each round); the inertia effect within Q-learning is a separate and much smaller quantity ($\Delta C=+0.010$ to $+0.041$ between $\rho=16$ and $\rho=4/50$, \S{}4.3) and is not shown here. Rows at $r=3$ are quasi-frozen (\S{}4.10); no advantage over Fermi is claimed for them.\label{tab2}}
\begin{tabularx}{\textwidth}{CCCCCC}
\toprule
\textbf{Topology} & \textbf{$r$} & \textbf{$\rho^*_{\mathrm{QL}}$} & \textbf{$C_{\mathrm{QL}}(\rho^*)$} & \textbf{$C_{\mathrm{Fermi}}$} & \textbf{Q vs Fermi gap} \\
\midrule
lattice & 6 & 16 & 0.865 & 1.000 & $-0.135$ \\
small\_world & 6 & 16 & 0.863 & 1.000 & $-0.137$ \\
scale\_free & 6 & 16 & 0.777 & 0.951 & $-0.174$ \\
\midrule
\multicolumn{6}{l}{\emph{Quasi-frozen branch ($r=3$, $\mathrm{frac}_{\text{init}}=0.5$, formally non-converged; see \S{}4.10):}} \\
lattice & 3 & --- & 0.457 & 0.000 & n/a \\
small\_world & 3 & --- & 0.470 & 0.000 & n/a \\
scale\_free & 3 & --- & 0.486 & 0.096 & n/a \\
\bottomrule
\end{tabularx}
\noindent\footnotesize At $r=3$ we report $\rho^*$ as ``---'' rather than 12000: the grid argmax exists on the $T=10^5$ window but does not correspond to a stationary optimum, and $C$ is close to $frac_{\text{init}}=0.5$ in all three topologies.
\end{table}

\subsection{Sensitivity to the Learning Rate $\alpha$: Is $\rho$ a Learning Rate?}

\emph{Preview.} A natural confound is whether $\rho$ is merely an effective learning rate. By varying $\alpha\in\{0.05,0.1,0.2\}$ we show that $\alpha$ strongly raises the overall cooperation level and moves the optimum toward smaller $\rho$, but less than proportionally to $1/\alpha$ (Fig. \ref{fig5}).

If the effect of $\rho$ were a mere artifact of Q-table memory, the optimum should shift as $\rho^*\propto1/\alpha$: learning faster (larger $\alpha$) amounts to compressing the effective timescale. The $\alpha$ sweep ($\rho\in\{2,4,6,8,10,16,20,30\}$, 30 replicates per cell) gives a mixed picture. First, $\alpha$ raises $C$ strongly across the whole $\rho$ range (lattice at $\rho=16$: $C=0.708$, $0.865$, $0.928$ for $\alpha=0.05$, $0.1$, $0.2$). Second, the optimum \textbf{does} move toward smaller $\rho$ as $\alpha$ increases: at $\alpha=0.05$, $C$ is still increasing at the largest grid value ($\rho=30$) in all three topologies, so the maximum lies at or beyond the edge of the grid; at $\alpha=0.1$ the argmax is $\rho=16$ in all three topologies; at $\alpha=0.2$ it is $\rho=16$ in lattice (with $\rho=10$ within $6\times10^{-4}$), $\rho=10$ in small-world and $\rho=6$ in scale-free. Between $\alpha=0.1$ and $0.2$ the quadratic vertex of $C$ vs $\log\rho$ moves from $14.5$ to $11.0$ (lattice), from $14.9$ to $10.0$ (small-world) and from $11.0$ to $6.0$ (scale-free), i.e.\ by a factor of $1.3$--$1.8$ rather than the factor 2 expected under $\rho^*\propto1/\alpha$. The decision interval therefore interacts with the learning rate but is \textbf{not a pure rescaling of it}; the resolution of the grid does not allow a sharper test.

\begin{figure}[H]
\centering
\includegraphics[width=0.85\textwidth]{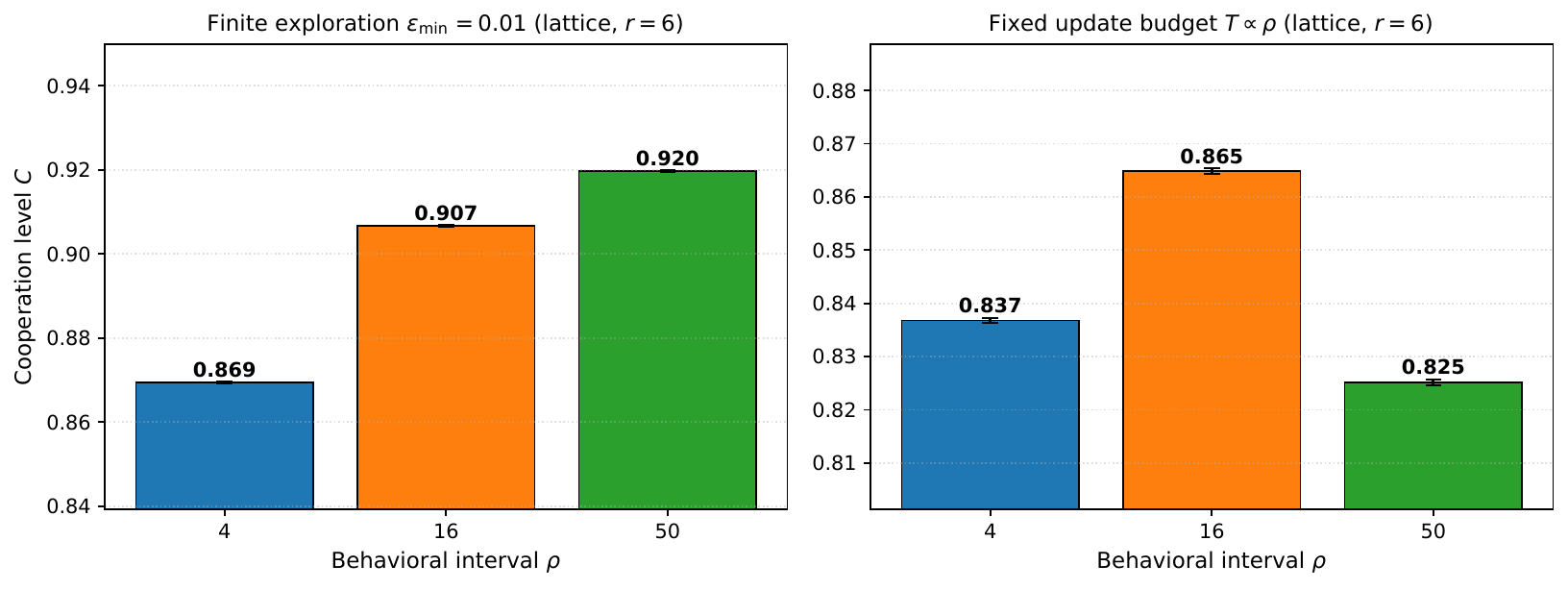}
\caption{Additional robustness controls (lattice, $r=6$, $N=10^4$, $n=30$ per $\rho$). Left: finite exploration $\varepsilon_{\min}=0.01$ yields a monotonically increasing $C(\rho)$ ($C_{4}=0.869<C_{16}=0.907<C_{50}=0.920$); the interior optimum disappears. Right: a fixed update budget $T\propto\rho$ reproduces the fixed-$T$ values ($C_{4}=0.837<C_{16}=0.865>C_{50}=0.825$); the interior optimum persists.\label{fig_chaos_controls_v2_1}}
\end{figure}

\begin{figure}[H]
\includegraphics[width=\textwidth]{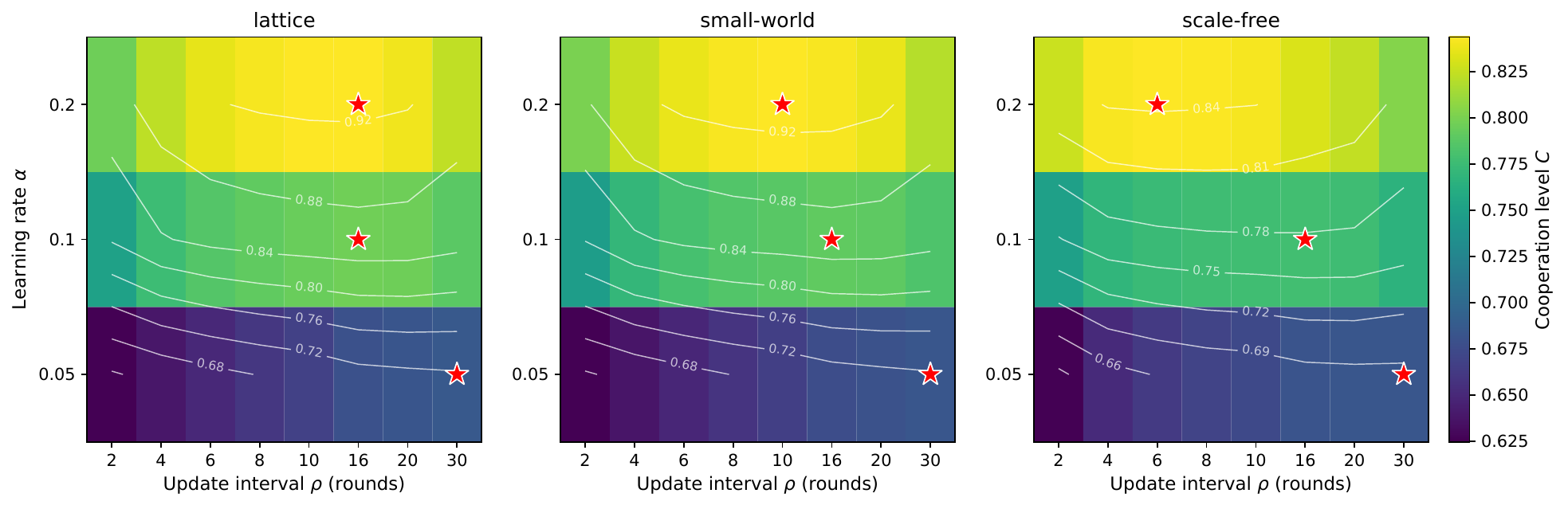}
\caption{Cooperation level $C$ as a function of $\rho$ and the learning rate $\alpha$ at $r=6$.\label{fig5}}
\end{figure}

Two additional controls address the possibility that the window is an artifact of the protocol: (i) Finite exploration $\varepsilon_{\min}=0.01$ (instead of quenched $0$) yields a monotonically increasing $C(\rho)$: $C_{4}=0.869$, $C_{16}=0.907$, $C_{50}=0.920$ (lattice, $r=6$, $n=30$ replicates). Cooperation is higher than with $\varepsilon_{\min}=0$ at every $\rho$, but the interior optimum disappears, and only 0--13\% of runs meet the convergence criterion because residual exploration keeps policies from freezing. (ii) Fixing the behavioral-update budget ($T\propto\rho$, here $T=6250\rho$, so every agent redecides the same number of times) gives $C_{4}=0.837$, $C_{16}=0.865$, $C_{50}=0.825$, identical to the fixed-$T$ values: under $\varepsilon_{\min}=0$ policies freeze long before $T=2.5\times10^4$, so the stationary $C$ does not depend on $T$ in this range and the interior optimum at $\rho=16$ persists (Fig.~\ref{fig_chaos_controls_v2_1}). The optimum is therefore not an artifact of the fixed-$T$ protocol or of the number of re-decisions, but it does depend on the absence of residual exploration.

Figure \ref{fig5} shows one heat map per topology at $r=6$, titled ``lattice'', ``small-world'' and ``scale-free''. In each map the horizontal axis is labelled ``Update interval $\rho$ (rounds)'' with one column per grid value ($\rho=2,\dots,30$) and the vertical axis is labelled ``Learning rate $\alpha$'' with ticks at 0.05, 0.1 and 0.2. Cell colour encodes the stationary cooperation level $C$ and the shared colorbar is labelled ``Cooperation level $C$''. Superimposed contour lines are annotated with their $C$ level, and a marker on each row indicates the argmax of $C$ over $\rho$ for that value of $\alpha$.

\unskip

\subsection{Evolutionary Stability of the Optimal Window}

\begin{figure}[H]
\includegraphics[width=\textwidth]{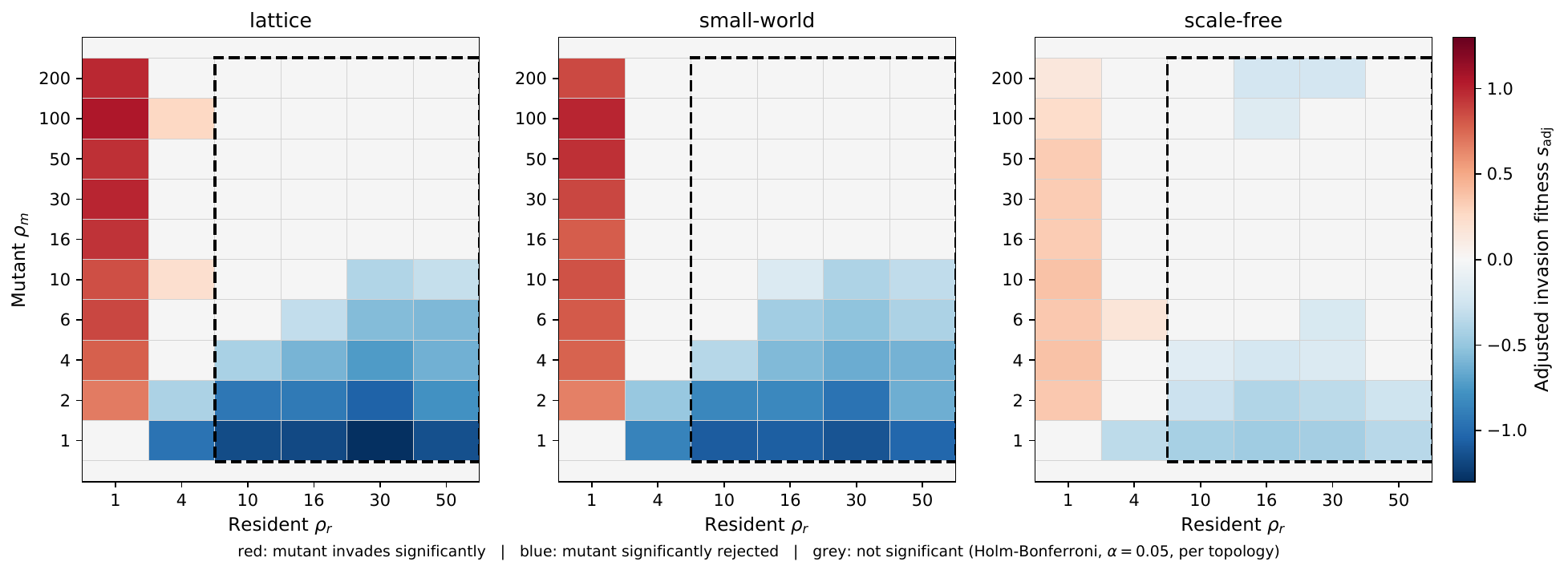}
\caption{Pairwise invasibility plot of the adjusted invasion fitness $s_{\mathrm{adj}}(\rho_m,\rho_r)$ by topology.\label{fig6}}
\end{figure}

\emph{Preview.} Finally, we ask whether the optimal inertia window could be sustained by selection itself. Using a pairwise invasion analysis with 1\% mutants on 30 paired replicates, we characterize the evolutionary stability of the decision interval (Fig.~\ref{fig6}).

The invasion analysis (\S{}2.7) tests whether the optimal inertia could be evolutionarily sustained. The design uses 30 paired replicates, identical networks and seeds across $\rho_m$ cells, and the adjusted invasion fitness $s_{\mathrm{adj}}(\rho_m,\rho_r)$ (diagonal-subtracted paired difference) with Holm-Bonferroni correction.

Across all three topologies, the fast-decision regime ($\rho_r=1$) is directionally invaded by higher-inertia mutants (positive and significant $s_{\mathrm{adj}}$ in all nine $\rho_m$ cells), consistent with the cooperation gradient $C(1)\approx0.68$--$0.70<C(16)\approx0.78$--$0.86$. The resident $\rho_r=4$ is still weakly invaded by some slower mutants in lattice ($\rho_m=10$ and $100$) and scale-free ($\rho_m=6$), with $p_{\mathrm{holm}}\approx0.02$--$0.03$ and $d_z\approx0.66$--$0.68$, but not in small-world. The intermediate window $\rho_r\in\{10,16,30,50\}$ shows no significant invasion by any mutant in any topology and rejects fast mutants (negative $s_{\mathrm{adj}}$, $p_{\mathrm{holm}}<0.05$; at least $\rho_m\le2$ in every case), while slow mutants are neutral ($s_{\mathrm{adj}}\approx0$, n.s.), except in scale-free, where $\rho_m=100$--$200$ are also rejected by $\rho_r=16$ and $\rho_m=200$ by $\rho_r=30$.

The non-invadable set is therefore $\rho_r\in[10,50]$ in lattice and scale-free and $\rho_r\in[4,50]$ in small-world (coarser invasion grid); it contains the cooperation-optimal window $\rho\in[10,30]$ from the fine $C(\rho)$ grid, and the two intervals are not in conflict. Throughout the rest of the paper the reported result is the cooperation window $\rho\in[10,30]$.

Figure \ref{fig6} corresponds to $r=6$, $N=10^4$, $T=10^5$ and 30 paired replicates, and shows three matrices side by side, titled ``lattice'', ``small-world'' and ``scale-free''. In each matrix the horizontal axis is labelled ``Resident $\rho_r$'' and the vertical axis ``Mutant $\rho_m$'', both with tick labels giving the tested interval values from $\rho=1$ to $\rho=100$. Cell colour encodes the adjusted invasion fitness $s_{\mathrm{adj}}$ on a diverging scale: red cells indicate a mutant that invades significantly, blue cells a mutant that is significantly rejected, and light-grey cells a non-significant outcome (Holm-Bonferroni per topology), with a common colour scale across the three panels; the colorbar is labelled ``Adjusted invasion fitness $s_{\mathrm{adj}}$''. A dashed rectangle outlines the resident range $\rho_r\in[10,50]$ and the diagonal $\rho_m=\rho_r$ is left blank.

\unskip

The stability is \textbf{weak} in the sense of adaptive dynamics: against mutants of similar or slower decision frequency $s_{\mathrm{adj}}$ is indistinguishable from zero (the 1\% mutants do not alter the cooperative equilibrium), while sufficiently fast mutants are expelled. Selection thus pushes populations away from the fast regime toward higher inertia, and it is neutral within $\rho\in[10,50]$: the optimal window is evolutionarily robust against rare mutants with an alternative decision scale, although selection does not discriminate among the residents inside it.

\subsection{Frozen-Initial Control at $r=3$: Is High Inertia Merely Lack of Dynamics?}

This control addresses the strongest concern: with $\rho=12000$, $T=10^5$, each agent redecides $\approx8$ times, and $\varepsilon$ decays in $\approx10^3$ rounds, so almost none of those draws occurs under exploration. The reported $C\approx0.457,0.470,0.486$ is close to the random $0.5$ initialization, suggesting the ``monotonic growth toward high inertia'' could be relaxation toward the initial condition rather than a sustained cooperative regime.

\begin{figure}[H]
\centering
\includegraphics[width=0.85\textwidth]{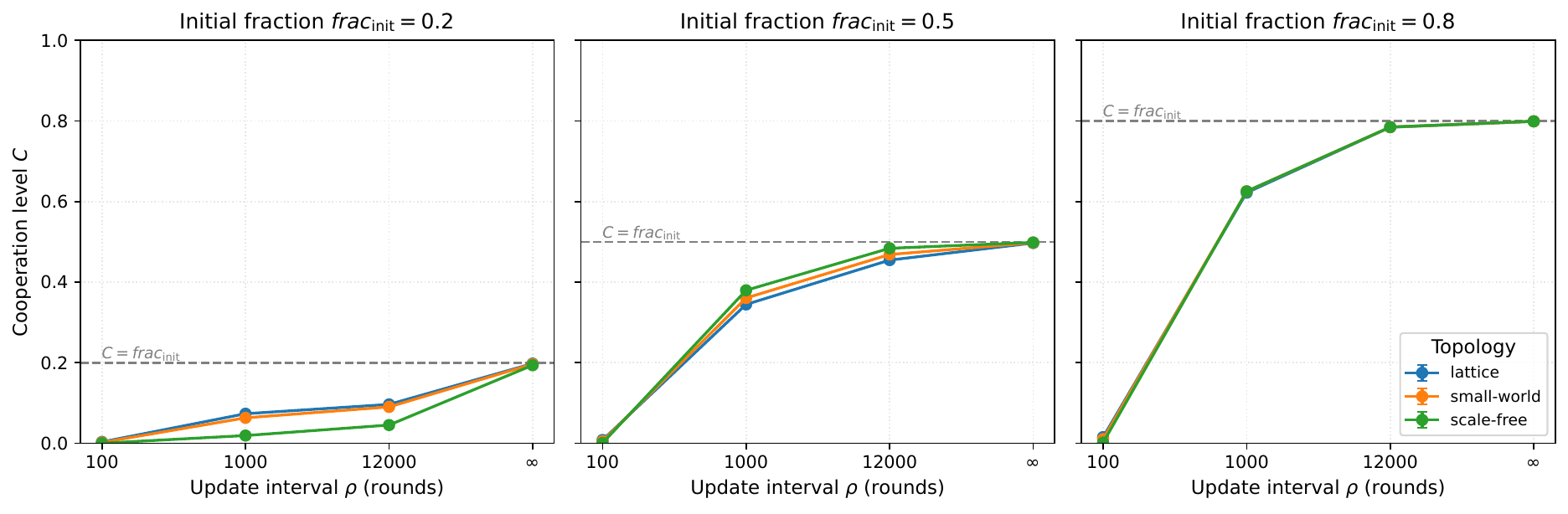}
\caption{Frozen-initial control at $r=3$ ($N=10^4$, $T=10^5$, 30 replicates per cell): cooperation $C$ vs $\rho$ for $frac_{\text{init}}=0.2,0.5,0.8$. Dashed grey lines mark $C=frac_{\text{init}}$. $\rho=\infty$ freezes at initialization and $\rho=12000$ stays close to it, indicating that the high-inertia increase is relaxation toward the frozen state.\label{fig_R1_v3}}
\end{figure}

We ran $\rho=\infty$ (never redecide, frozen initial action) and varied $frac_{\text{init}}\in\{0.2,0.5,0.8\}$ for $r=3$, $\rho\in\{100,1000,12000,\infty\}$ on lattice/small-world/scale-free ($N=10^4$, $T=10^5$, 30 replicates per cell, 1080 runs, results in \texttt{results/E8\_frozen\_initial.csv}). Figure~\ref{fig_R1_v3} shows that $\rho=\infty$ indeed freezes $C\approx frac_{\text{init}}$ (mean $\pm$ SEM over topologies and replicates: $0.2\to0.196\pm0.001$, $0.5\to0.498\pm0.001$, $0.8\to0.799\pm0.001$), while $\rho=12000$ stays close to and ordered by the initialization ($C=0.785$ vs $0.799$ at $\infty$ for $frac_{\text{init}}=0.8$; $0.469$ vs $0.498$ for $0.5$), with a larger downward drift at $frac_{\text{init}}=0.2$ ($0.078$ vs $0.196$), and $\rho=100$ collapses to $C\le0.01$ regardless of $frac_{\text{init}}$. The $r=3$ branch is therefore \emph{not} a high-cooperation regime but a transient retention of the initial condition, whose drift remains ultra-slow within the $T=10^5$ window. Accordingly, we describe it throughout as a quasi-frozen regime with ultra-slow drift, report $C$ alongside $frac_{\text{init}}$ in Table~\ref{tab2}, and claim no cooperative fixed point and no advantage over the Fermi baseline at this synergy level.

\subsection{Inertia per se vs Learning: Scope of the Fermi Comparison}

A Fermi imitator can be frozen for $\rho$ rounds exactly as in \S{}2.4, so behavioral dwell time is not exclusive to the learning model. The standard Fermi baseline of \S{}4.7 therefore isolates \emph{Q-learning vs imitation}, but it does not isolate \emph{inertia per se}, and the two effects it separates are of very different size and origin. The gap with respect to corrected standard Fermi ($-0.14$ to $-0.17$) shows that Fermi imitation outperforms Q-learning in this regime, as spatial reciprocity under imitation efficiently drives the population to full cooperation. The interior optimum within Q-learning ($\Delta C=+0.010$ to $+0.041$ between $\rho=16$ and $\rho=4/50$; $p_{\text{holm}}\le1.6\times10^{-10}$, $d_z\in[1.75,10.41]$, \S{}4.3) is the effect attributable to the timescale decoupling, and it is an order of magnitude smaller than the Q-vs-Fermi gap.

The present design also includes a Fermi$_{\rho}$ control: the same Fermi rule with staggered phases $\phi_i$ and dwell time $\rho$, run on identical networks with 30 paired replicates (block EF, \S{}3.3). The result closes what earlier versions of this work identified as the principal open control: Fermi$_{\rho}$ reaches $C\approx1.000$, $1.000$, $0.935$ at $\rho=4$, $C\approx0.989$, $1.000$, $0.971$ at $\rho=16$ and $C\approx0.967$, $1.000$, $0.913$ at $\rho=50$ (lattice, small-world, scale-free respectively). In lattice it decreases monotonically with $\rho$ and in small-world it stays at full cooperation, so \textbf{no interior optimum appears in these two networks}; in scale-free it is highest at $\rho=16$ on this three-point grid, so a dwell-time optimum for imitation on heterogeneous networks cannot be excluded without a finer grid. (Fermi$_{\rho}$ runs on the lattice at $\rho\ge16$ do not meet the convergence criterion, i.e.\ they are still drifting slowly in the tail.) In all cases Fermi$_{\rho}$ remains at near-full cooperation ($C\ge0.91$), far above Q-learning ($C\le0.865$): behavioral dwell time alone, without value learning, does not reproduce the intermediate cooperation levels and the inertia-adaptability balance reported here. Accordingly, every claim about $\rho$ is stated as a property of Q-learning with decoupled timescales, and not merely as a consequence of generic behavioral inertia.

\subsection{Distribution of Q-updates and Multi-Agent Stabilization}

\begin{figure}[H]
\centering
\includegraphics[width=0.60\textwidth]{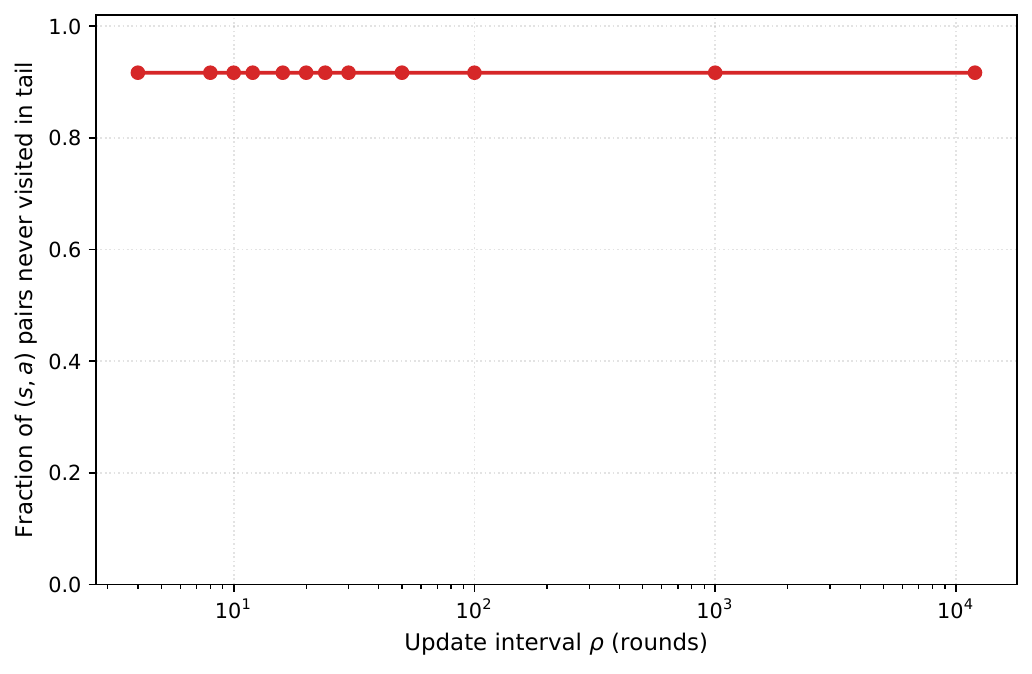}
\caption{Fraction of $(s,a)$ pairs never visited in the stationary window vs $\rho$ (lattice, $N=10^4$, $r=6$, 30 replicates). The fraction is $\approx11/12$ for all $\rho$: in the frozen stationary window each agent visits a single state-action pair.\label{fig_R2_v3}}
\end{figure}

As stated in \S{}2.3, the update frequency is constant in $\rho$ while its distribution over state-action pairs is not, so $\rho$ is best understood as governing an off-policy TD update on a frozen-behavior environment. As a cheap diagnostic we measured the fraction of $(s,a)$ pairs never visited in the stationary window $[T-\tau_{\text{tail}},T)$ as a function of $\rho$ (lattice, 30 replicates; Figure~\ref{fig_R2_v3}). It equals $\approx0.917=11/12$ for every $\rho$ from 4 to 12000: in the stationary window policies are frozen (zero switching rate) and local neighborhoods no longer change, so each agent visits a single state-action pair out of the 12 in its table. The diagnostic therefore saturates and does not discriminate between $\rho$ values. The off-policy character of the update is structural (the alternative action is never updated while an action is frozen), but its $\rho$-dependence would have to be measured during the transient rather than in the stationary window. The framing of $\rho$ as a stabilizer of multi-agent learning, which makes the environment locally stationary while values are estimated [40,41], remains a hypothesis that this diagnostic neither supports nor rejects.

\section{Discussion}

The discussion is organized as: (1) brief summary of the problem and the method used, (2) analysis and discussion of the results, (3) final conclusions, and (4) future work.

\subsection{Summary of the Problem and Method}

The central question of this work is whether and how the temporal decoupling between value learning and behavioral execution affects the evolution of cooperation in spatial public goods games when agents learn via Q-learning. Classical implementations conflate the two timescales: the Q-table is updated and the policy is re-evaluated in the same round. We introduced the behavioral update interval $\rho$ as an independent control parameter ---the policy is redrawn every $\rho$ rounds while the Q-table is updated every round--- with random individual phases $\phi_i$ to avoid global synchrony. The model was evaluated on three qualitatively distinct topologies (regular lattice, Watts-Strogatz small-world, and Barabási-Albert scale-free) with $N=10^4$ and mean degree 4, under the disciplined protocol detailed in \S{}4.1: fixed simulation time $T=10^5$ for all $\rho$, vanishing residual exploration ($\varepsilon_{\min}=0$), paired network realizations across $\rho$ conditions, and a paired Fermi imitation baseline that lacks an adjustable update interval. An invasion analysis (PIP) with 1\% mutants heterogenized only in $\rho$ completed the assessment of evolutionary stability.

\subsection{Analysis and Discussion of Results}

The response surface $C(r,\rho)$ separates two regimes governed by the public-goods synergy $r$. At high benefit ($r=6$) cooperation is non-monotonic in $\rho$ with a robust internal optimum in the window $\rho\in[10,30]$ (grid argmax at $\rho=16$; quadratic fit vertex at 11--13), statistically robust across all three topologies (paired $p\le1.6\times10^{-10}$, Holm-Bonferroni; Wilcoxon $p<10^{-5}$; concavity $p<0.001$; bootstrap $P(a<0)=1.0$; flat near-peak variation $<0.012$ in $[10,30]$). At low benefit ($r=3$) the measured curve increases with $\rho$, but the frozen-initial control of \S{}4.10 shows this branch to be retention of the random initial condition under ultra-slow drift rather than an inertia-sustained cooperative state: at $\rho=\infty$ the system freezes at $C\approx frac_{\text{init}}$, and $\rho=12000$ tracks it closely. The substantive result is therefore confined to the high-benefit regime; at low benefit the only robust statement is the collapse to defection at $\rho=100$ ($C\approx0.01$), i.e.\ that fast re-decision destroys cooperation, without a corresponding claim that slow re-decision creates it.

We interpret the high-benefit optimum as a balance between two processes on distinct timescales: fast learning, which updates information every round, and slow policy re-evaluation, which freezes behavior for $\rho$ rounds. With $\rho\to1$ the agent changes behavior before consolidating learned information; with intermediate $\rho$ the agent holds a behavior long enough for the environment to generate feedback and for cooperator clusters to stabilize; with very large $\rho$ the policy freezes and stops adapting. This inertia--adaptability trade-off is the temporal scale separation of Roca et al. [20,21] translated to a reinforcement-learning protocol, where the hierarchy between the update scale and the environment's reaction scale controls which strategy is selected --- here as an agent attribute ($\rho_i$) rather than a global environmental parameter.

Three lines of evidence support this interpretation against alternatives. First, spatial coherence (mean connected cluster size) traces the same U-shaped curve as $C(\rho)$ and peaks at $\rho=16$ (e.g., lattice 53$\rightarrow$89$\rightarrow$42 for $\rho=4,16,50$), whereas the individual $Q_C-Q_D$ gap increases overall with $\rho$ and correlates only weakly and negatively with $C$ (run-level Pearson $r$ between $-0.02$ and $-0.34$), and the policy switching rate vanishes in the stationary window --- the optimum is associated with spatial structure, not with a simple Q-value advantage or transient dynamics. Second, the imitation baseline reaches $C_{\mathrm{Fermi}}=1.00$--$0.95$ at $r=6$ (standard Fermi correctly implemented), so the Q vs Fermi gap ($-0.14$ to $-0.17$) reflects the update rule and favors imitation. The interior optimum within Q-learning ($\Delta C=+0.010$ to $+0.041$, paired) is the inertia effect proper; the Fermi$_{\rho}$ control, which stays at near-full cooperation and shows no interior optimum in lattice and small-world (\S{}4.11), indicates that it is tied to value learning. Third, $\rho$ is not a pure learning rate in disguise: increasing $\alpha\in\{0.05,0.1,0.2\}$ raises $C$ across the whole $\rho$ range and moves the optimum toward smaller $\rho$, but by less than the factor predicted by $\rho^*\propto1/\alpha$ (\S{}4.8).

The disciplined protocol is itself part of the contribution. Fixing $T$, eliminating residual exploration, and pairing networks removes three confounds that have affected previous SPGG-Q-learning work: more absolute learning time for larger $\rho$, drift masked as stationarity, and variance from independent network draws. The protocol controls further delimit the validity domain: fixing the behavioral-update budget instead of $T$ leaves the optimum unchanged, whereas residual exploration $\varepsilon_{\min}=0.01$ removes it (\S{}4.8). All simulations use $\gamma=0.9$; the dependence of the window on the discount factor was not explored here. Scale independence is confirmed within $N=10^3$--$10^4$: the grid argmax stays in $[10,20]$ with stable peak heights and preserved topology ordering.

Evolutionary stability is consistent with, but weaker than, the social optimum. The PIP analysis (30 paired replicates, Holm-Bonferroni corrected) shows a clear directional gradient: $\rho_r=1$ is directionally invaded by all nine higher-inertia mutants, $\rho_r=4$ is weakly invaded in lattice and scale-free, and the entire window $\rho_r\in\{10,16,30,50\}$ ---including the social maximum $\rho_r=16$--- is non-invadable in all three topologies and expels the fastest mutants. Stability is weak against mutants of similar or slower decision frequency (neutral $s_{\mathrm{adj}}\approx0$): the selective pressure, when significant, points toward higher inertia and away from the fast regime that destroys cooperation, but it does not discriminate among residents inside the window.

\subsection{Final Conclusions}

In response to our question, and thanks to the experimental design that allows attributing the effect to $\rho$ ---fixed simulation time $T$, zero residual exploration, and paired tests on the same network realization---, we find that \textbf{the decoupling of value updating (every round) from behavioral updating (every $\rho$ rounds) is associated with a robust intermediate-timescale optimum in SPGG with Q-learning, whenever the public goods benefit is sufficiently high.} At $r=6$, $C(\rho)$ reaches an internal maximum in the window $\rho\in[10,30]$ (grid argmax at $\rho=16$; quadratic fit of $C$ vs $\log\rho$ at $\sim11$--13), robust to topology and network size ($N=10^3$--$10^4$) at $\gamma=0.9$ and $\varepsilon_{\min}=0$, which associates with maximum spatial coherence of cooperator clusters and is absent in the standard imitation control. At $r=3$ the system collapses to defection when re-decision is fast ($C\approx0.01$ at $\rho=100$), but the apparent recovery at high inertia is retention of the initial condition rather than restored cooperation, and we make no claim of a second cooperative regime there. The behavioral update interval is therefore a control parameter whose effect is regime-dependent: within the high-benefit regime it accounts for a paired $\Delta C$ of $+0.010$ to $+0.041$ in cooperation, an effect that is modest in magnitude but highly robust. A Fermi$_{\rho}$ control with matched dwell time stays at near-full cooperation for all $\rho$ and shows no interior optimum in lattice and small-world, indicating that the U-shaped response at intermediate cooperation levels is tied to value learning; in scale-free a weak maximum at $\rho=16$ on a three-point grid leaves this question open for heterogeneous networks (\S{}4.11). The gap with respect to the standard Fermi baseline ($-0.14$ to $-0.17$) reflects that Fermi imitation achieves near-full cooperation via spatial reciprocity, while Q-learning stabilizes at intermediate levels under the same network conditions. The decoupling is also evolutionarily robust: the invasion analysis shows that the fast regime is directionally invaded by higher-inertia mutants, while the optimal window $\rho\in[10,30]$ is not significantly invaded by any mutant (\S{}4.9).

For reporting, we recommend: state the robust result as the window $\rho\in[10,30]$ rather than a point value (the grid argmax is $\rho=16$ but the quadratic vertex is 11--13 with CIs excluding 16 and a flat near-peak); include the converged-run fraction alongside each mean; document the three eliminated confounds and the paired control; and report the complete paired statistics (t, W, $p$, $p_{\mathrm{holm}}$, $d_z$). The validity domain established here is $\gamma=0.9$ with $\varepsilon_{\min}=0$.

\subsection{Future Work}

Several directions follow naturally. The dwell-time Fermi$_{\rho}$ control, now reported in \S{}4.11, indicates that the interior optimum is tied to value learning in lattice and small-world; a finer $\rho$ grid for Fermi$_{\rho}$ on scale-free networks would settle the remaining case. Several further lines stand out. First, the $r$-dependence was mapped as an exploratory response surface with no formal phase boundary; a finer $r\times\rho$ grid with finite-size scaling could locate a critical synergy $r_c$ for the onset of non-monotonicity. Second, $\rho$ was homogeneous within each simulation (except the invasion analysis); allowing co-evolution of $\rho_i$ as a heritable trait with mutation and selection, in the spirit of the coevolutionary-games programme [31], could reveal the adaptive dynamics of decision frequency and whether the population self-organizes to the $\rho\in[10,30]$ window from arbitrary initial distributions, given that the invasion analysis finds selection neutral within $\rho\in[10,50]$. Third, the present state is the discretized fraction of cooperating neighbors; richer states (e.g., payoff histories, reputation, or environmental feedback as in [12,13]) and alternative exploration schedules may modulate the optimal window; the discount factor, fixed here at $\gamma=0.9$, and finite residual exploration, which removes the optimum, are natural dimensions to map. Fourth, testing human or human--AI hybrid groups where decision inertia can be experimentally manipulated would assess the behavioral plausibility of the inertia--adaptability balance beyond simulated agents. Finally, extending the analysis to dynamic or temporal networks ---where the interaction topology itself evolves on a timescale comparable to $\rho$ [39]--- could uncover coupled resonances between network rewiring and behavioral inertia; success-driven relocation [38] and self-organization across coupled layers [37] are natural settings in which the rewiring and decision timescales would compete directly.

\section{Conclusion}

Decoupling the fast timescale of value learning from the slower timescale of behavioral execution reveals an interior optimum for cooperation in spatial public goods games with Q-learning. The effect is regime-dependent (present at high synergy, absent at low), topologically robust, scale-independent within $N=10^3$--$10^4$, not reducible to a pure learning-rate rescaling, and evolutionarily robust against rare faster mutants; it is modest in magnitude ($+0.010$ to $+0.041$, paired) and should not be conflated with the Q-vs-Fermi gap ($-0.14$ to $-0.17$), which reflects the update rule rather than the timescale decoupling; a Fermi$_{\rho}$ control indicates that the U-shape is tied to value learning in lattice and small-world. As a slow-fast system, the model shows how inertia can stabilize the cooperative fixed point via spatial coherence, with the disappearance of the optimum under residual exploration and ultra-slow drift at $r=3$ marking the limits of that stabilisation --- a minimal mechanism for inertia-induced pattern formation relevant to complex-systems perspectives. The window $\rho\in[10,30]$ (established for $\gamma=0.9$, $\varepsilon_{\min}=0$, accumulated payoffs, $r>G$ coordination regime on regular lattices) therefore deserves to be treated as a design dimension for learning agents in structured social dilemmas rather than as an implementation detail, with the caveat that its magnitude is modest and its mechanism only partly specific to the learning dynamics.

\paragraph*{Funding.} This research received no external funding.

\begin{sloppypar}
\paragraph*{Data Availability.} All data supporting the reported results are archived at Zenodo (DOI: \href{https://doi.org/10.5281/zenodo.22998321}{10.5281/zenodo.22998321}) and in CSV files with one row per run (\texttt{E1\_r6\_rho\_grid.csv} for the core $r=6$ grid, \texttt{EF\_fermi\_controls.csv} for the Fermi and Fermi$_{\rho}$ controls, \texttt{E8\_frozen\_initial.csv} for the frozen-initial control; SHA-256 checksums in \texttt{hashes.txt}); the simulation and analysis code is provided in \texttt{sim\_core.py}, \texttt{run\_experiments.py} and \texttt{make\_figures.py}. Network and agent seeds per replicate are listed in Table~\ref{tab1}. The CSV files contain the stationary-window summary of every run; since all seeds are fixed, any individual run, including its full time series, can be regenerated exactly with \texttt{run\_experiments.py}.
\end{sloppypar}

\paragraph*{Acknowledgments.} The authors thank the developers of the open-source scientific software used in this study.

\paragraph*{Conflicts of Interest.} The authors declare no conflicts of interest.

\section*{Abbreviations}
The following abbreviations are used in this manuscript:\\

\noindent
\begin{tabular}{@{}ll}
SPGG & spatial public goods game\\
Q-learning & Q-learning reinforcement learning\\
SEM & standard error of the mean\\
WS & Watts--Strogatz\\
BA & Barabási--Albert
\end{tabular}

\end{document}